\documentclass[pdflatex,sn-nature]{sn-jnl}

\usepackage{graphicx}
\usepackage{amsmath,amssymb,amsfonts}
\usepackage{bm}
\usepackage{braket}
\usepackage{booktabs}
\usepackage{tabularx}
\usepackage{caption}
\usepackage{dcolumn}
\usepackage[dvipsnames]{xcolor}
\definecolor{violet}{rgb}{0,0,0}

\hypersetup{hidelinks}

\newcommand{\SMTabModels}{Supplementary Table~S1}
\newcommand{\SMTabLaser}{Supplementary Table~S2}
\newcommand{\SMTabSigma}{Supplementary Table~S3}
\newcommand{\SMTabSigmaT}{Supplementary Table~S4}
\newcommand{\SMTabSigmaMu}{Supplementary Table~S5}
\newcommand{\SMTabSigmaOmega}{Supplementary Table~S6} 
\newcommand{\SMTabSigmaDk}{Supplementary Table~S7} 
\newcommand{\SMTabPhases}{Supplementary Table~S9}
\newcommand{\SMFigBands}{Supplementary Fig.~S1}

\newcommand{\SMFigSigmaDephasingT}{Supplementary Fig.~S3} 
\newcommand{\SMFigIntensity}{Supplementary Fig.~S7} 
\newcommand{\SMFigPerpPar}{Supplementary Fig.~S8}

\newcommand{\SMDantas}{the Supplementary Information section on the continuum multi-Weyl model}
\newcommand{\SMChern}{the Supplementary Information section on the $k_z$-resolved Chern number} 
\newcommand{\SMNuFour}{the Supplementary Information section on charge-four nodes}

\begin{document}

\title[All-optical probing of topological charge in mWSMs]{All-optical probing of topological charge in Weyl and multi-Weyl semimetals}

\author[1]{\fnm{Josu\'e} \sur{Gonz\'alez}}
\author[1]{\fnm{Victor} \sur{Bernal}}
\author[1]{\fnm{Daniela} \sur{Vargas}}
\author[2]{\fnm{Dasol} \sur{Kim}}
\author[3]{\fnm{Varsha} \sur{Subramanyan}}
\author[4]{\fnm{{Wenlong}} \sur{Gao}}
\author[4]{\fnm{Camilo} \sur{Granados}}
\author[5]{\fnm{David} \sur{Reis}}
\author[6,7]{\fnm{Vladislav {S.}} \sur{Yakovlev}}
\author[3,8]{\fnm{Avadh} \sur{Saxena}}
\author*[1,9,10]{\fnm{Alexis} \sur{Chac\'on}}\email{alexis.chacon-s@up.ac.pa}

\affil[1]{\orgdiv{Departamento de F\'isica, \'Area de F\'isica}, \orgname{Universidad de Panam\'a}, \orgaddress{\street{Ciudad Universitaria 3366 Octavio Mendez Pereira}, \city{Panama City}, \country{Panama}}}

\affil[2]{\orgdiv{Department of Materials Science and Engineering}, \orgname{Pohang University of Science and Technology}, \orgaddress{\city{Pohang}, \postcode{37673}, \country{Korea}}}

\affil[3]{\orgdiv{Theoretical Division, T-4}, \orgname{Los Alamos National Laboratory}, \orgaddress{\city{Los Alamos}, \state{New Mexico}, \postcode{87545}, \country{USA}}}

\affil[4]{\orgdiv{Eastern Institute of Technology},  \orgaddress{\city{Ningbo},  \country{China}}}

\affil[5]{\orgdiv{Stanford PULSE Institute}, \orgname{SLAC National Accelerator Laboratory}, \orgaddress{\city{Menlo Park}, \state{California}, \postcode{94025}, \country{USA}}}

\affil[6]{\orgdiv{Laboratory for Attosecond Physics}, \orgname{Max-Planck-Institute of Quantum Optics}, \orgaddress{\city{Garching}, \country{Germany}}}

\affil[7]{\orgname{Ludwig-Maximilians-Universit\"at M\"unchen}, \orgaddress{\city{Garching}, \country{Germany}}}

\affil[8]{\orgdiv{Center for Nonlinear Studies (CNLS)}, \orgname{Los Alamos National Laboratory}, \orgaddress{\city{Los Alamos}, \state{New Mexico}, \postcode{87545}, \country{USA}}}

\affil[9]{\orgname{Sistema Nacional de Investigaci\'on de Panam\'a}, \orgaddress{\street{Building 205, Ciudad del Saber}, \city{Clayton}, \country{Panama}}}

\affil[10]{\orgdiv{Centro de Investigaci\'on con T\'ecnicas Nucleares}, \orgname{Universidad de Panam\'a}, \orgaddress{\city{Panama City}, \country{Panama}}}%

\date{\today}

\abstract{Weyl and multi-Weyl semimetals provide a natural platform for addressing a~fundamental question in topological quantum matter{\color{violet}:} can the topological~charge of a Weyl node be extracted from an optical measurement? We~theoretically investigate this question across the weak- and strong-field regimes for monopole charges $\nu=1,2,3,4$.~In the weak-field regime, {\color{violet} our time-domain simulations recover the known proportionality of} the quantum anomalous-transverse {\color{violet}Hall} optical conductivity {\color{violet} to the Berry curvature and} the topological charge.~By decomposing the three-dimensional response into two-dimensional Brillouin-zone slices, we connect the conductivity to the $k_z$-resolved Chern number and optically retrieve $\nu_v^{\rm (opt)}\simeq1,2,3$.~{\color{violet}For} the $\nu=4$ model, despite its charge-four Weyl nodes, time-reversal and crystalline symmetries cancel the macroscopic transverse response.~{\color{violet}At strong fields,} high-harmonic generation reveals a second topology-sensitive route.~Under linearly polarized driving, the harmonic yield {\color{violet}increases systematically} with $\nu$, consistent with the charge dependence of the interband dipoles.~Helicity, circular dichroism, ellipticity dependence, and symmetry selection rules provide complementary information{\color{violet}, and the circular dichroism of the fifth harmonic changes sign between trivial and topological phases of the same Hamiltonian}.~Our results establish a direct weak-field route to the~topological charge when symmetry permits and suggest that this information~may also be extracted from the nonlinear high-harmonic response.}


\maketitle

\section{Introduction}
Topological semimetals occupy a distinctive place at the interface between
relativistic quantum field theory and condensed-matter physics, where
low-energy excitations can behave as Dirac, Majorana, or Weyl quasiparticles
and give rise to robust electronic properties associated with band
topology~\cite{BurkovPRL2016,ZeePUP2010,RevModPhys.87.137}.
Among them, Weyl semimetals (WSMs) host linear crossings between valence and
conduction bands, namely Weyl nodes (WNs), in 3D momentum
space.~These crossings emerge when either time-reversal symmetry (TRS) or
inversion symmetry (IS) is broken, producing nondegenerate touching points
that act as sources and sinks of Berry curvature (BC) in reciprocal
space~\cite{WanPRB2011,BurkovPRL2011,BurkovNatMat2016,Armitage2018}.
In close analogy with ``magnetic monopoles", each WN carries a quantized
topological charge determined by the flux of the BC,
${\bm\Omega}_m(\mathbf{k})$, through a closed surface enclosing the node,
\begin{equation}
\nu_m =
\frac{1}{2\pi}
\oint_S
{\bm\Omega}_m(\mathbf{k})\cdot d{\bm S},
\label{eq:chern}
\end{equation}
which corresponds to a Chern number~\cite{WanPRB2011,BurkovPRL2011,
BurkovNatMat2016,Armitage2018}.~Conventional WSMs, experimentally realized
in TaAs, NbAs, TaP, and NbP~\cite{XuSci2015,XuNatPhys2015,
Xu2Sci2015,Armitage2018}, carry unit topological charges
$\nu_m=\pm1$, while the total charge within the Brillouin zone (BZ)
vanishes according to the Nielsen--Ninomiya
theorem~\cite{Armitage2018,Nielsen1NPB1981,Nielsen2NPB1981}.
{ The} WNs give rise to characteristic phenomena such as Fermi-arc surface
states, anomalous Hall transport, the chiral anomaly, and nonlinear optical
responses~\cite{WanPRB2011,XuSci2015,BurkovPRL2014,Nielsen1983,
HuangPRX2015,MorimotoSciAdv2016,HubenerNatComm2017}.
A richer topological structure emerges in multi-Weyl semimetals (mWSMs),
whose WNs can carry higher monopole charges. Double- and triple-Weyl nodes
with $\nu=2$ and $3$, {respectively, are stabilized by
crystalline rotational symmetries and exhibit nonlinear dispersion in the
plane transverse to the nodal direction~\cite{XuPRL2011,Fang2012}.
Candidate double-Weyl semimetals include HgCr$_2$Se$_4$~\cite{XuPRL2011}
and SrSi$_2$~\cite{HuangPNAS2016}, whereas the
$\mathrm{A}(\mathrm{MoX})_3$ family
($\mathrm{A}=\mathrm{Rb},\mathrm{Tl}$; $\mathrm{X}=\mathrm{Te}$) has been proposed to accommodate triple-Weyl nodes~\cite{Liu2017}. More generally, the realization of higher-charge Weyl
structures requires appropriate crystalline symmetry constraints~\cite{Fang2012,Zhang2020,CuiPRB2021}. For example, LaIrSi-type materials have been proposed as
platforms for twofold quadruple Weyl nodes with $|\nu|=4$~\cite{Zhang2020}.} The enhanced and strongly structured BC surrounding higher-charge nodes, together with their anisotropic dispersion, can substantially modify anomalous transport and nonlinear optical responses~\cite{Fang2012,HuangPRB2017,AhnPRB2017,
Gopal3PRB2023}.

{Magneto-optical Kerr and Faraday rotations have been theoretically proposed as probes of Weyl topology, with the Faraday response predicted to exhibit an explicit dependence on the monopole charge in multi-Weyl semimetals{\color{violet}~\cite{Kargarian2015,Ghosh2023}}. However, a direct optical reconstruction of the multi-Weyl topological charge from the anomalous Hall optical conductivity remains largely unexplored experimentally.}~{\color{violet} Such all-optical, contact-free probes are also relevant for applications, since topological materials are being developed as platforms for quantum and spintronic devices~\cite{BreunigNatRevPhys2022} and for optoelectronics~\cite{WangiScience2021}.}

\begin{figure}[t]
    \centering    \includegraphics[width=0.95\linewidth]{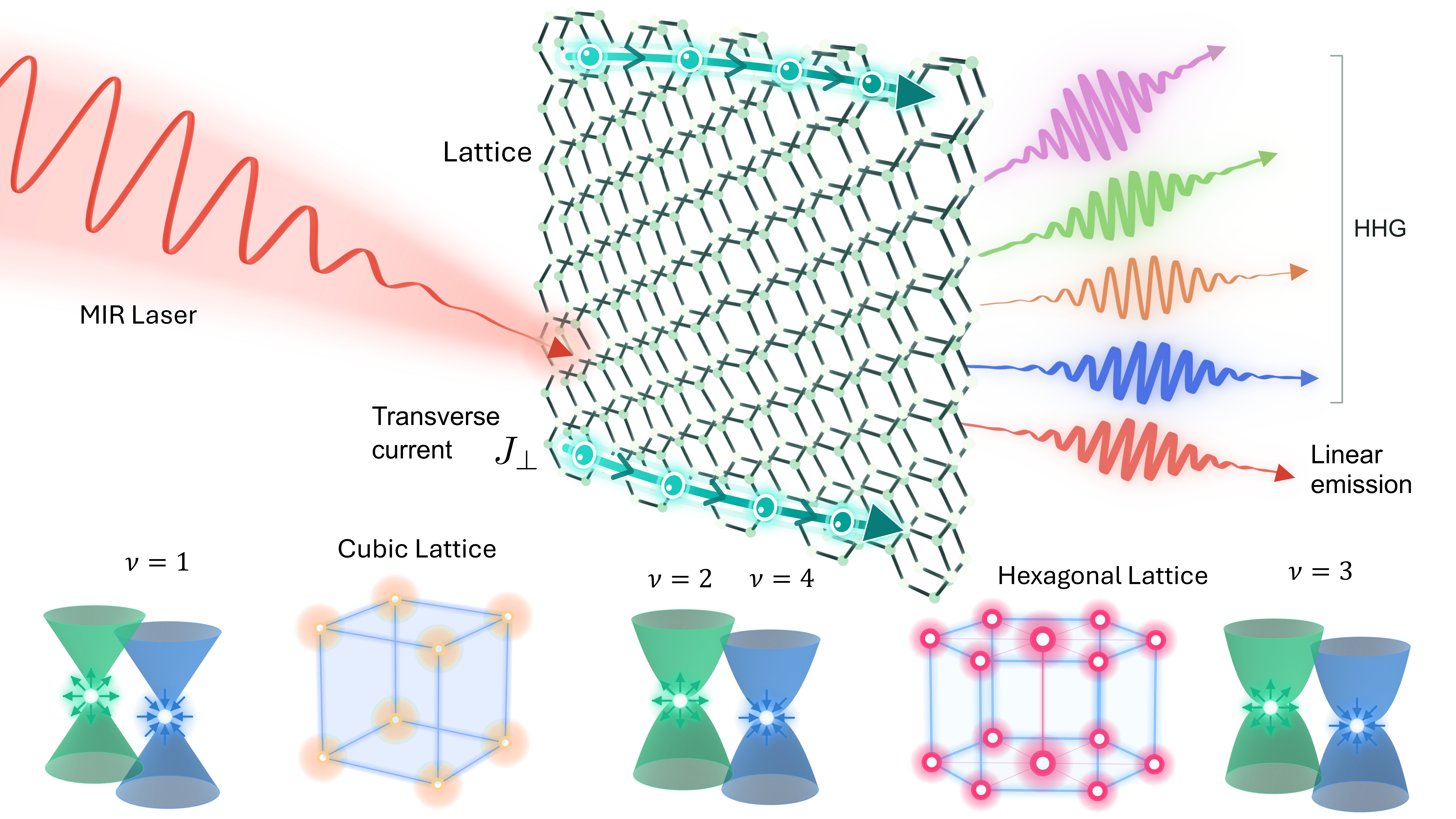}
    \caption{\small{\bf Ultrafast linear and nonlinear optical responses across Weyl and
    multi-Weyl semimetals.}
    Schematic representation of weak- and strong-field MIR interactions with
    WSMs and mWSMs characterized by topological charges {$\nu=1,2,3,4$}~and distinct crystalline symmetries.~In the weak-field regime, the
    fundamental response includes the QAT current and associated anomalous Hall
    optical conductivity, which is governed by the BC and can provide a direct
    connection to the underlying topological charge under appropriate symmetry
    conditions. In the strong-field regime, nonlinear electron--hole dynamics
    generate {high harmonics} whose intensity and polarization properties depend on the band
    dispersion, interband dipole matrix elements, QGT, and crystalline symmetry.
    The harmonic yield and polarization observables therefore provide
    complementary, generally indirect fingerprints of Weyl topology. The
    schematic illustrates these two complementary optical routes: a weak-field
    linear response that can directly track the topological charge and a
    strong-field highly nonlinear response that encodes the combined influence
    of topology, quantum geometry, and crystalline symmetry.
    }
    \label{fig:fig00}
\end{figure}

These properties of mWSMs motivate the central question of this work:
\emph{How can the topological charge of WSMs and mWSMs be tracked and
ultimately extracted from their optical response?} We address this question
through two complementary regimes of light--matter interaction,
schematically illustrated in Fig.~\ref{fig:fig00}.~The first route operates
in the weak-field regime, where the response is dominated by the fundamental
frequency and remains within linear response.~We focus on the quantum~anomalous-transverse (QAT) current and its associated anomalous Hall optical~conductivity, $\sigma_{yx}$.~~{The medium
is driven by a weak field $E_x\hat{\bf x}$ and the observable is the
orthogonal emission at the fundamental, $J_y(\omega_0)$, which the driving
beam cannot contaminate; its slope in $E_x$ gives $\sigma_{yx}$, and its ratio
to the intrinsic conductivity of the $\nu=1$ reference defines an optical estimate of
the monopole charge, $\nu_v^{\rm(opt)}$.}~Because this transverse response is governed by~the BZ-integrated BC, it can provide a direct connection between an~experimentally accessible optical observable and the underlying topological charge under appropriate symmetry conditions. This connection can also be~understood through the quantum geometric tensor (QGT).~For a two-band system, the interband dipole
{$\mathbf{d}_{cv}(\mathbf{k})=i\langle u_{c}(\mathbf{k})|
\nabla_{\mathbf{k}}|u_{v}(\mathbf{k})\rangle$, with $|u_{c,v}\rangle$ the
cell-periodic Bloch states, defines the dipole-product tensor
$d_{cv}^{j*}d_{cv}^{i}$ ($i,j=x,y,z$), which} contains the quantum metric in
its real part and the BC in its imaginary antisymmetric part, thereby linking
the optical coupling to the quantum geometry of the electronic
states~\cite{ProvostCMP1980,RestaTEPJB2011,AhnPRX2020}.

The second route operates in the strong-field regime, where high-harmonic
generation (HHG), as schematically shown in Fig.~\ref{fig:fig00}, provides a highly nonlinear probe of the electronic
structure and quantum geometry.~When an intense mid-infrared (MIR) field
drives a solid, nonlinear intra- and interband dynamics generate high
harmonics whose intensity, polarization, and spectral structure depend on the band dispersion, transition matrix elements, Berry curvature, and crystalline symmetries~\cite{VampaPRL2014,OsikaPRX2017,LvNatureComuni2021,
UzanNaturePhotonics2020,LangerNature2016,ReimannNature2018,KimIOPP2024,
LaninOptica2017,LuuNatureComuni2018,VampaPRL2015,YouNaturePhysics2017,
HHGSolidsMoS2,LangerNature2018,HeinrichNatureComuni2021}.~High harmonic spectroscopy (HHS) has consequently emerged as an all-optical probe of topological phases and transitions in Chern insulators~\cite{MitraNature2024}, WSMs~\cite{Gopal3PRB2023,Gopal1PRB2023,Gopal2PRB2023}, and 3D topological insulators such as Bi$_2$Se$_3$~\cite{BaykushevaNanoLetters2021,BaykushevaPRA2021}.~Polarization-resolved observables, including helicity ($h$), circular dichroism
(CD), and ellipticity dependence, provide particularly sensitive signatures
of these nonlinear and nontrivial dynamics, especially in topological Chern insulators~\cite{ChaconPRB2020,HeideNaturePhotonics2022,
KimMDPI2022,AtsushiPRB2024}.~In contrast to the linear QAT response,
however, these highly nonlinear observables generally provide indirect
fingerprints of the topological charge because they simultaneously depend on
the QGT, band dispersion, interband dipole matrix elements, node arrangement,
and crystalline symmetry~ {
\cite{HeideNaturePhotonics2022,SchmidNature2021,SilvaNatPho2019,ChaconPRB2020,BaykushevaPRA2021,KimJourPhy2023}}.

In this work, we establish and compare these two complementary optical routes
across WSMs and mWSMs with topological charges ranging from $\nu=1$ to $4$.
In the weak-field regime, we {\color{violet}first recover, through a complementary interband route, the known relation between} the QAT response {\color{violet}and} the $k_z$-resolved Chern number{\color{violet}~\cite{BurkovPRL2011,YangPRB2011,HuangPRB2017,AhnPRB2017}}, {\color{violet}showing} that the topological charge can be retrieved from the {\color{violet}simulated} linear optical response for~{$\nu=1,2,3$} under the symmetry conditions considered here{\color{violet}, and we quantify the temperature, chemical-potential, and frequency windows in which this retrieval holds}.~The $\nu=4$~model provides an important counterexample: despite its nonzero topological~charge and finite local BC, symmetry enforces cancellation of the macroscopic~transverse response.~In the strong-field regime, we investigate the HHG yield~and polarization properties, including $h$, CD, and ellipticity dependence, as~complementary topology-sensitive observables.~These nonlinear responses~encode the combined influence of monopole charge, QGT, node arrangement, and
crystalline symmetry, providing indirect fingerprints of the underlying Weyl
topology and quantum geometry.
\section{Microscopic electronic currents and optical responses}
\label{sec:microscopic_currents}
The linear and nonlinear optical responses of WSMs and mWSMs are determined by the laser-driven current. Within the time-dependent density matrix (TDDM){ \cite{VampaPRL2014,YuePRA2020}}, the total current is decomposed into interband and intraband contributions. The interband current, associated with the coherent polarization between valence and conduction bands, is
\begin{equation}
\mathbf{J}_{\mathrm{er}}(t)
=
-\frac{ie}{\hbar}
\int_{\mathrm{BZ}}
\varepsilon_g\!\left(
\mathbf{K}-\frac{e}{\hbar}\mathbf{A}(t)
\right)
\mathbf{d}_{cv}^{*}\!\left(
\mathbf{K}-\frac{e}{\hbar}\mathbf{A}(t)
\right)
\rho_{cv}(\mathbf{K},t)
[d^{3}\mathbf{K}]
+\mathrm{c.c.},
\label{eq:InterBandCurrent00}
\end{equation}
{\color{violet}where $\varepsilon_g(\mathbf{k})=\varepsilon_c(\mathbf{k})-\varepsilon_v(\mathbf{k})$ is the band-energy gap.} {Here, $e<0$ denotes the electron charge,
$[d^3\mathbf K]=d^3\mathbf K/(2\pi)^3$, and
$\mathbf{K}$ is the canonical crystal momentum, which
labels the electron trajectory and is conserved during the pulse,
so that the instantaneous kinetic momentum is
$\mathbf{k}(t)=\mathbf{K}-e\mathbf{A}(t)/\hbar$;}
$\mathbf{d}_{cv}({\bf k})$ is the interband dipole matrix element and
$\rho_{cv}=b_c(\mathbf{k},t)b_v^{*}(\mathbf{k},t)$ is the interband coherence,\,{ defined in terms of the time-dependent probability amplitudes $b_\mu(\mathbf{k},t),\;\mu=v,c$}.~Its time evolution is obtained from the TDDM described in the Supplementary Information. The interband current describes the coherent
electron--hole dynamics responsible for an important part of the emitted fundamental and HHG radiation.
The intraband contribution is 
\begin{equation}
\mathbf{J}_{\mathrm{ra}}(t)
=
e\sum_m
\int_{\mathrm{BZ}}
\mathbf{v}_m\!\left({ \mathbf{K}-\frac{e}{\hbar}\mathbf{A}(t) }\right)
\rho_m(\mathbf{K},t)
[d^{3}\mathbf{K}],
\label{eq:IntaBandCurrent00}
\end{equation}
where $\mathbf{v}_m={ \frac{1}{\hbar}}\nabla_{\mathbf{k}}\varepsilon_m(\mathbf{k})$ and
$\rho_m$ are the band velocity and population, respectively. The total current is
\begin{equation}
\mathbf{J}(t)
=
\mathbf{J}_{\mathrm{er}}(t)
+
\mathbf{J}_{\mathrm{ra}}(t),
\end{equation}
and the emitted spectrum is obtained from its Fourier transform {\cite{VampaPRL2014,GaardeOPG2022}.~Importantly, when} the interband contribution dominates, the optical response becomes directly sensitive to the quantum geometry of the system
\cite{ProvostCMP1980,RestaTEPJB2011,MaNatMat2021,TormaPRL2023}.
For a two-band system, the interband dipole-product tensor is related to the QGT through
\begin{equation}
d_{cv}^{j*}({\bf k})d_{cv}^{i}({\bf k})
\equiv
g_{ji}({\bf k})
-
\frac{i}{2}\Omega_{ji}({\bf k}),\label{eq:qGeometryTensor}
\end{equation}
up to the convention adopted for the interband Berry connection
\cite{ProvostCMP1980,AhnPRX2020,AhnNatPhys2021,GaardeOPG2022,JiangPRL2018}.
Its real and imaginary parts therefore contain information about the quantum metric and BC, respectively \cite{AhnPRX2020,HolderPRR2020,BhallaPRL2022}.
{\color{violet}This two-band relation applies when the optical transitions at $\hbar\omega_0$ involve only the pair of bands that forms the nodes, which requires $\hbar\omega_0$ to lie below the onset of transitions to remote bands in a real material.}
~For mWSMs, this connection is particularly relevant because the eigenstates and their quantum geometry inherit the dependence on the topological charge $\nu$ { \cite{Fang2012,Dantas2018,AhnPRB2017}}. Consequently, the dipole matrix elements and BC entering the interband response also depend on $\nu$. For the continuum model discussed by Dantas \textit{et al.}
\cite{Dantas2018}, the dipole product contains an explicit dependence
$d_{cv}^{j*}d_{cv}^{i}=\nu^{2}W^{(\nu)}_{ji}(\mathbf{k})$ for in-plane
indices $i,j\in\{x,y\}$, {where $W^{(\nu)}_{ji}$ is the
charge-reduced dipole-product tensor obtained by factoring out the $\nu$-fold
winding of the Bloch spinor from the in-plane dipole components; it is given
in closed form in \SMDantas,
and retains a residual dependence on $\nu$ through the transverse momentum
and the coupling $\alpha_{\nu}$}.~This provides a microscopic route by which
the topology and chirality of the WNs can become encoded in the optical
response.
\section{Linear optical response}
\label{sec:linear_response}

\begin{figure}[h!]
    \centering
    \includegraphics[width=1\textwidth]{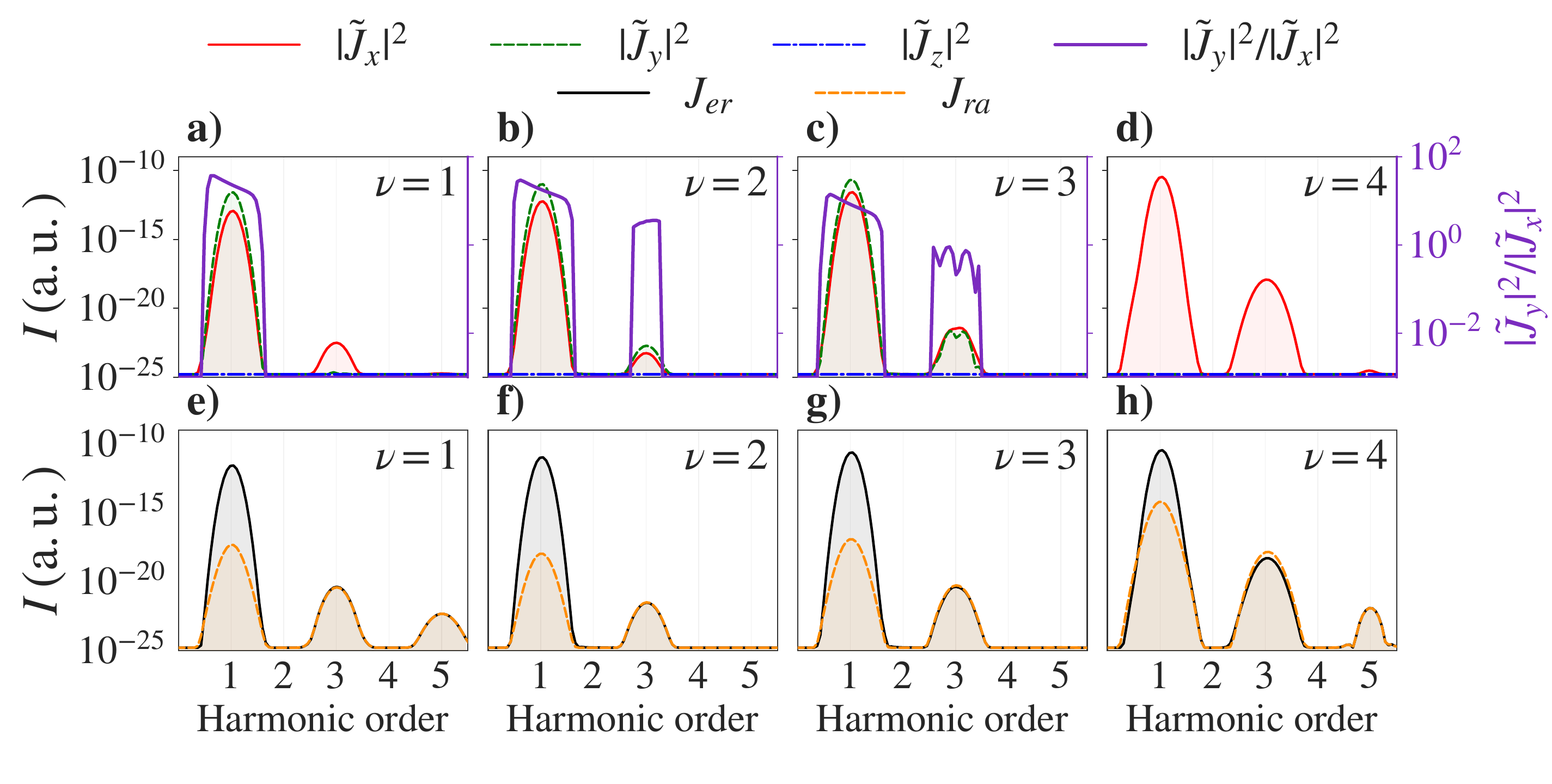} \caption{\small{\textbf{Linear optical response from Weyl to multi-Weyl semimetals.}
    Spectral components
    $\tilde{J}_x(\omega)$, $\tilde{J}_y(\omega)$, and~$\tilde{J}_z(\omega)$ under an $\hat x$-polarized field for topological~charges {$\nu=1,2,3,4$}.~{\color{violet}The harmonic order $n$ labels the spectral component at $\omega=n\omega_0$.}~Panels (a)--(d) show the total current components. {The violet curve (vertical right axis) shows the Hall-to-longitudinal intensity ratio $|\tilde{J}_{y}(\omega)|^{2}/|\tilde{J}_{x}(\omega)|^{2}$.}
    Panels (e)--(h) compare the interband ($J_{\rm er}$) and
    intraband ($J_{\rm ra}$) contributions. The weak driving field,
    $E_0=1.0\times10^{-5}$~a.u. ($I_0=3.51\times10^{6}$~W/cm$^2$),
    has $\hbar\omega_0=0.2479$~eV ($\lambda_0=5.0~\mu$m). {The weak-field calculations use $T_2=1000$~a.u.\
($24.2$~fs)}. {\color{violet}The higher orders ($n=3,5$) are perturbative corrections, $\tilde J(n\omega_0)\propto E_0^{\,n}$, contained in the full TDDM solution; their intensities lie at least eight orders of magnitude below that of the fundamental, confirming that the response at $\omega_0$ is linear.}
    The interband response dominates, while the quantum
    anomalous-transverse (QAT) response vanishes for $\nu=4$.}
    }
    \label{fig:Fig002AC}
\end{figure}

We first investigate the weak-field optical response of WSMs and mWSMs
with topological charges ranging from $\nu=1$ to $4${\color{violet}, described by the tight-binding models given in Methods,} driven by a linearly polarized (LP)
electric field along the $\hat x$-axis. The field intensity is chosen such
that the emission is dominated by the fundamental frequency $\omega_0$ and
the system remains within the linear-response regime.
Figure~\ref{fig:Fig002AC} shows the 3D components of the induced current together with their interband and intraband contributions.
For {$\nu=1,2,3$}, the transverse current $J_y$ dominates the optical response, whereas $J_x$ is weaker and $J_z$ is negligible.~The interband contribution dominates by { several orders} of magnitude at the weak-field intensity considered here{\color{violet}, about five orders in the amplitude of the transverse current at $\omega_0$}.{\color{violet}~This follows from the acceleration theorem, $\mathbf{k}(t)=\mathbf{K}-e\mathbf{A}(t)/\hbar$, with $e<0$ the electron charge~\cite{AshcroftMermin1976,VampaPRB2015}: a filled band displaced in momentum carries no intraband current, so the intraband current requires excited carriers, whose population is of second order in the field and whose displacement is proportional to $A_0=E_0/\omega_0$, about $0.2\%$ of $\pi/a$ at $E_0=10^{-5}$~a.u. Hence $\tilde J_{\rm ra}(\omega_0)\propto E_0^{3}$, whereas $\tilde J_{\rm er}(\omega_0)\propto E_0$, and with the chemical potential at the nodes no carriers are present before the pulse. At the third and higher orders, both contributions are of the same order in the field, $\tilde J(n\omega_0)\propto E_0^{\,n}$, which is why they become comparable in Fig.~\ref{fig:Fig002AC}(e)--(h).}~In contrast, the transverse response vanishes for the $\nu=4$ model.~These results motivate our analysis of $J_y$ as the relevant QAT current and its connection to the underlying topology. {\color{violet}Only odd harmonic orders appear in Figs.~\ref{fig:Fig002AC} and \ref{fig:fig03}. They result from dynamical symmetries that combine a spatial operation, which reverses the field and the current, with a half-cycle shift, $t\to t+\pi/\omega_0$, that restores the field~\cite{AlonPRL1998,NeufeldNatCommun2019,MulserBauer2010}. For the models $\nu=1,2,3$, this spatial operation is inversion, while $\nu=4$ breaks inversion. Its rotation $C_{2z}$ plays the same role for $J_x$ and $J_y$. In addition, $C_{2x}$ reverses $J_y$ and $J_z$ but not a field along $\hat x$, so both components vanish; $C_{2y}$ likewise gives $J_x=J_z=0$ for a field along $\hat y$.}
The microscopic connection between the interband response and topology
follows from the interband dipole matrix elements.~For a two-band system,
{\color{violet}the product of interband dipole matrix elements is the QGT of Eq.~\eqref{eq:qGeometryTensor}: its real part, $g_{ji}({\bf k})$, is the quantum metric, and its imaginary part is proportional to the BC, $\Omega_{ji}({\bf k})$.}~Thus, the same quantum geometry that characterizes the electronic eigenstates enters directly into the interband optical response. The dominance of { the interband current }$J_{\rm er}$ observed
in Fig.~\ref{fig:Fig002AC} provides the microscopic basis for connecting the
weak-field transverse response to the BC.~{As noted above,
$J_y$ is orthogonal to the driving polarization, so the entire first-harmonic
emission in this channel is generated by the medium.}
\noindent For an $\hat x$-polarized field, the surviving transverse response is governed~by $\Omega_v^z$ (BC of the valence band across ${\hat z}$-axis), whereas symmetry suppresses the out-of-plane component~$J_z$.~The topological information is instead contained
in the interband component current $J_y$ obtained from Eq.~\eqref{eq:InterBandCurrent00} after considering our weak-field approach { \cite{JosueTELORSep2026}}~{\color{violet} (derived in \SMChern)}, which in the linear regime satisfies
\begin{equation}
J_y(t)=\sigma_{yx}(\omega_0)E_x(t),
\label{eq:QATCurrent00}
\end{equation}
where the anomalous Hall optical conductivity is
\begin{equation}
\sigma_{yx}(\omega_0)=
\frac{e^2}{\hbar}
\int_{\rm BZ}\frac{d^3{\bf k}}{(2\pi)^3}
\frac{
\varepsilon_g^2({\bf k})\Omega_v^z({\bf k})
}{
\varepsilon_g^2({\bf k})
-
(\hbar\omega_0+i\hbar/T_2)^2
}.
\label{eq:QATConductivity01}
\end{equation}
Here, $\varepsilon_g$ is the energy difference between the conduction and
valence bands and $T_2$ is the phenomenological dephasing time.
{A longer $T_2$ reduces dephasing broadening of the
weak-field Hall response; its numerical dependence is examined in
\SMChern\ and \SMFigSigmaDephasingT.}
Equation~\eqref{eq:QATConductivity01} makes explicit that the QAT response is governed by the BC integrated over the full BZ{\color{violet}; for $T_2\to\infty$ it reduces to the two-band Kubo formula for the intrinsic optical Hall conductivity, evaluated for multi-Weyl semimetals in Ref.~\cite{AhnPRB2017}. Our derivation, the weak-field limit of the interband current of the TDDM~\cite{JosueTELORSep2026}, is a complementary route to the Kubo and quantum-kinetic treatments~\cite{AhnPRB2017,CulcerPRB2017}: it reaches the same result but connects it directly to the time-domain simulations used throughout this work}.

\begin{figure}[h!]
    \centering    \includegraphics[width=1.05\textwidth]{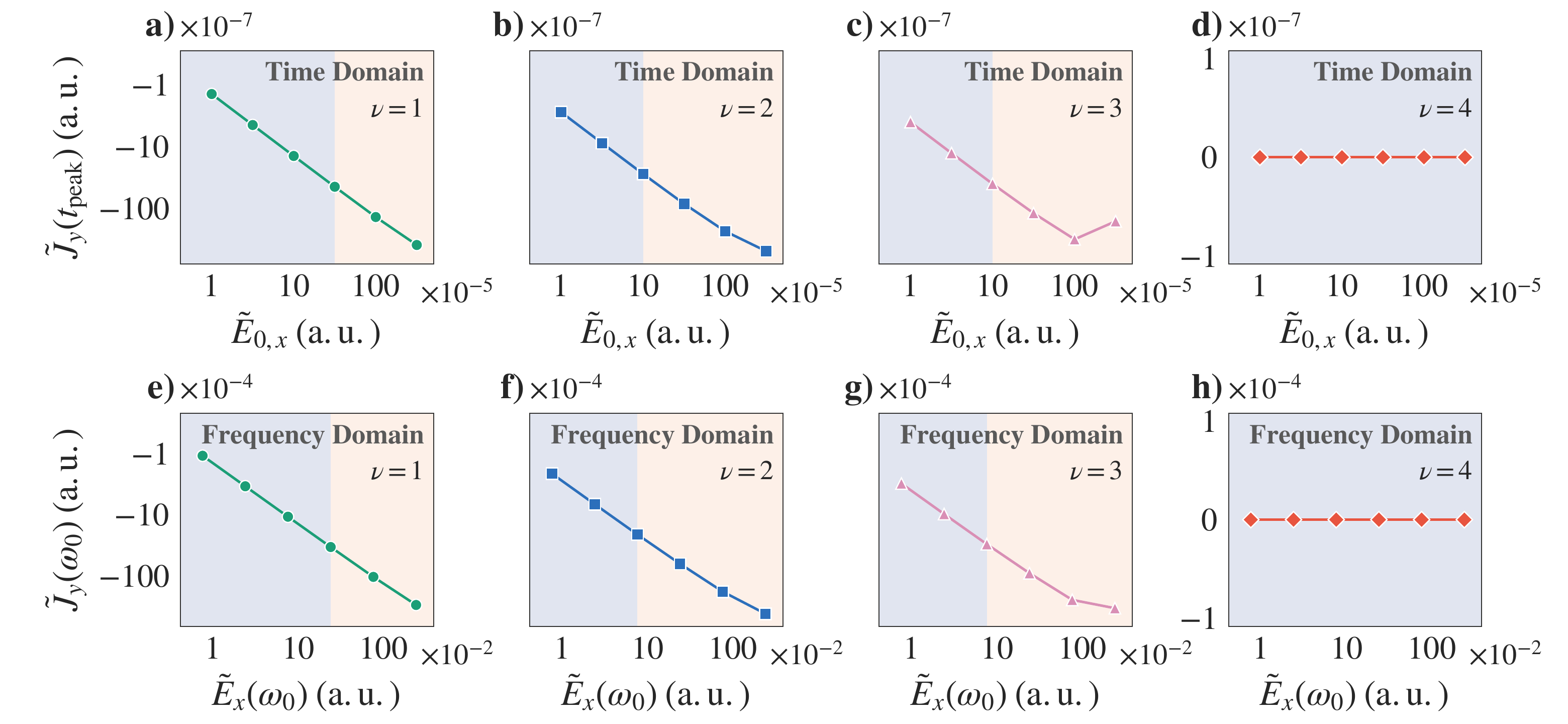}
    \caption{\small{\textbf{Quantum anomalous-transverse optical response.}~
Panels (a)--(d) display the time-domain relationship between $J_y$ and
$E_x$, whereas (e)--(h) show the corresponding frequency-domain
relationship between $\tilde{J}_y(\omega_0)$ and
$\tilde{E}_x(\omega_0)$ for {$\nu=1,2,3,4$}.
{The lavender- and peach-shaded regions correspond to the
linear and nonlinear regimes, respectively.}
The slopes obtained independently from the time- and frequency-domain
recover the quantum anomalous-transverse conductivity for
{$\nu=1,2,3$} (see \SMChern), whereas the transverse response vanishes for $\nu=4$.
{The optical conductivities and topological charges extracted from the
frequency-domain slopes are compared with the static Brillouin-zone
results in Table~\ref{tab:optical_chern}; the corresponding fixed-field
dephasing-time scan is reported in \SMTabSigma.}
}}
    \label{fig:JvsE01}
\end{figure}

\noindent The connection to the topological charge becomes particularly transparent
in the clean static limit ($\omega_0\to0$, $T_2\to\infty$).~Decomposing the 3D BZ into 2D~slices at fixed $k_z$,~we define the slice Chern number
\begin{equation}
\nu_v(k_z)=
\frac{1}{2\pi}
\int_{\rm BZ_{\perp}}
dk_xdk_y\,
\Omega_v^z(k_x,k_y;k_z),
\label{eq:ChernNumberSlices00}
\end{equation}
which gives
\begin{equation}
\sigma_{yx}(0)=
\frac{e^2}{4\pi^2\hbar}
\int dk_z\,\nu_v(k_z)
=
\frac{e^2}{4\pi^2\hbar}\,
{\tilde\nu}\,\Delta k_W .
\label{eq:QuantizeConductivitymWSMs00}
\end{equation}
Here, ${\tilde\nu}=\pm \nu$ is the topological Chern number of the mWSM, $\Delta k_W$ denotes the separation between the WNs{, a
structure shared with the anomalous Hall response of Weyl semimetals derived
in Ref.~\cite{BurkovPRL2011}}~{\color{violet}(see also Ref.~\cite{YangPRB2011}) and generalized to multi-Weyl semimetals in Refs.~\cite{HuangPRB2017,AhnPRB2017}. Equation~\eqref{eq:QuantizeConductivitymWSMs00} is therefore a known result, which our complementary route recovers from the interband current alone, Eq.~\eqref{eq:InterBandCurrent00}: as shown in the discussion of Fig.~\ref{fig:Fig002AC}, the intraband current contributes at $\omega_0$ only at third order in the field. This extends earlier TDDM studies of the first-harmonic anomalous current in Weyl semimetals~\cite{MedicPRB2024} to multi-Weyl lattice models}.~Because the {$\nu=1,2,3$} models considered here have the same $\Delta k_W=\pi/a$, their intrinsic transverse conductivities scale directly with the topological charge. {\color{violet}Simulations with the nodes moved to $ak_W=\pi/3$ and $2\pi/3$, at fixed nodal velocity, confirm that at fixed $\nu$ the simulated conductivity also follows $\Delta k_W$, to within $4.3\%$ (\SMTabSigmaDk).}~Thus, the QAT response provides a direct optical route to $\nu$ when the BZ-integrated BC is not canceled by symmetry. 
{\color{violet}Equations~\eqref{eq:QATConductivity01} and \eqref{eq:QuantizeConductivitymWSMs00} are evaluated at zero temperature with the chemical potential at the Weyl nodes, i.e., with a filled valence band and an empty conduction band, which is also the initial state of our simulations.~A finite chemical potential adds a Drude-like intraband current~\cite{AshbyPRB2014}, which reduces the interband-to-intraband ratio of the longitudinal current but has no $xy$ component in our $C_4$- and $C_6$-symmetric models~\cite{Nye1957}, so that $J_y$ remains governed by the BC.~The corrections due to temperature, chemical potential, and driving frequency are quantified in \SMChern\ and summarized at the end of this section.}
{\color{violet}We extract $\sigma_{yx}$ from linear fits through the origin of $J_y$ versus $E_x$ in the time domain and of $\widetilde{J}_y$ versus $\widetilde{E}_x$ at $\omega_0$; both give consistent results within the linear-response regime (Fig.~\ref{fig:JvsE01}).}
For the first three models, the extracted conductivities follow the
topological scaling predicted by Eq.~\eqref{eq:QuantizeConductivitymWSMs00}.
{For the common Weyl-node separation $\Delta k_W=\pi/a$,
that equation gives
$|\sigma_{yx}^{(0)}|=e^2|\nu|/(4\pi a\hbar)${\color{violet}, which defines} the optically inferred charge magnitude,}
\begin{equation}
|\nu_v^{(\rm opt)}|
=
\frac{4\pi a\hbar}{e^2}
\left|\sigma_{yx}^{\rm (opt)}\right|,
\label{eq:nuopt}
\end{equation}
{Table~\ref{tab:optical_chern} compares {\color{violet}them with the optical estimates obtained from the frequency-domain slopes in Fig.~\ref{fig:JvsE01}}.

\begin{table*}[htbp]
\caption{{\textbf{Intrinsic Hall conductivity and optical
retrieval of the topological-charge magnitude.} The intrinsic reference
$\sigma_{yx}^{(0)}$ is evaluated from the slice-Chern-number integral over the
Brillouin zone. The optical estimate $\sigma_{yx}^{\rm(opt)}$ is extracted
from a fit through the origin to the weak-field spectral interband-current
response at $T_2=1000$~a.u. Conductivities are given in
$10^{-2}$~a.u.}}
\label{tab:optical_chern}
\centering

\small
\setlength{\tabcolsep}{6pt}
\begin{tabular}{@{}cccc@{}}
\toprule
$\nu$
& $\sigma_{yx}^{(0)}$
& $\sigma_{yx}^{\rm(opt)}$
& $|\nu_v^{\rm (opt)}|$ \\
\midrule
1 & $-1.404$ & {$-1.416$} & {$1.009$}\\
2 & $-2.807$ & {$-2.791$}& {$1.989$}\\
3 & $-4.211$ & {$-4.025$}& {$2.868$}\\
\bottomrule
\end{tabular}
\end{table*}
}
The $\nu=4$ model provides a fundamentally different case.~Although its
individual WNs carry a nonzero monopole charge and finite local BC, the
Hamiltonian preserves TRS and its WNs are located at the TRS-invariant
momenta $\Gamma$ and $R$. Consequently,
$\boldsymbol{\Omega}(-\mathbf{k})=-\boldsymbol{\Omega}(\mathbf{k})$, and
symmetry-related contributions cancel upon integration over the full BZ.
The QAT conductivity is therefore well defined but vanishes,
$\sigma_{yx}=0$, while the longitudinal optical response can remain finite.
This result {\color{violet}illustrates, in a charge-four lattice model, a known} limitation of the direct optical
retrieval: the macroscopic anomalous Hall response is governed not by the
monopole charge alone, but also by the interplay among local topology, node
arrangement, crystalline symmetry, and full-BZ integration.~{\color{violet}In particular, the anomalous Hall conductivity of a WSM is proportional to the separation between nodes of opposite chirality in momentum space~\cite{BurkovPRL2011,YangPRB2011,BurkovPRL2014,HuangPRB2017,AhnPRB2017}, and it vanishes when TRS is present~\cite{XiaoRMP2010,NagaosaRMP2010,Armitage2018}. A symmetry-protected two-band charge-four node requires a cubic point group~\cite{CuiPRB2021}, and no cubic point group admits an anomalous Hall vector~\cite{Nye1957}. A finite $\sigma_{yx}$ therefore requires either lowering the symmetry or a fine-tuned model with separated $\pm4$ nodes, for which Eq.~\eqref{eq:QuantizeConductivitymWSMs00} is recovered with $|\tilde\nu|=4$ (\SMNuFour).}

The weak-field response thus {\color{violet}realizes} the first of the two optical routes introduced in Fig.~\ref{fig:fig00}:~{\color{violet}our time-domain simulations yield the topological Hall response to within $5\%$, confirming that} the QAT conductivity can provide direct access to the topological charge when symmetry allows for a finite transverse response.{\color{violet}~Within the present models, this retrieval is robust: for $T_2\ge500$~a.u.\ the optically inferred charges lie within $5\%$ of their integer values (\SMTabSigma); at room temperature, the static conductivity changes by less than $3\%$ and the optical one at $\omega_0$ by less than $0.2\%$ (\SMTabSigmaT); for $|\mu|\le50$~meV, the static conductivity changes by less than $4\%$ (\SMTabSigmaMu); for $\hbar\omega\lesssim0.5$~eV, well below the lowest interband critical points at $1.6$--$2.5$~eV, the optical conductivity stays within about $5\%$ of its static value (\SMTabSigmaOmega); and simulations with different node separations follow $\nu\,\Delta k_W$ to within $4.3\%$ (\SMTabSigmaDk).~At higher intensities, this scaling breaks down through saturation of the interband current, at intensities that decrease with $\nu$ (\SMFigIntensity).}~Next, we investigate the complementary non-perturbative strong-field regime, where HHG provides indirect topology-sensitive signatures through its intensity and polarization properties~{ \cite{SilvaNatPho2019}}.

\section{High harmonic generation { in multi-Weyl semimetals}}
\label{sec:HHG_response}
\begin{figure}[h]
    \includegraphics[width=0.85\textwidth]{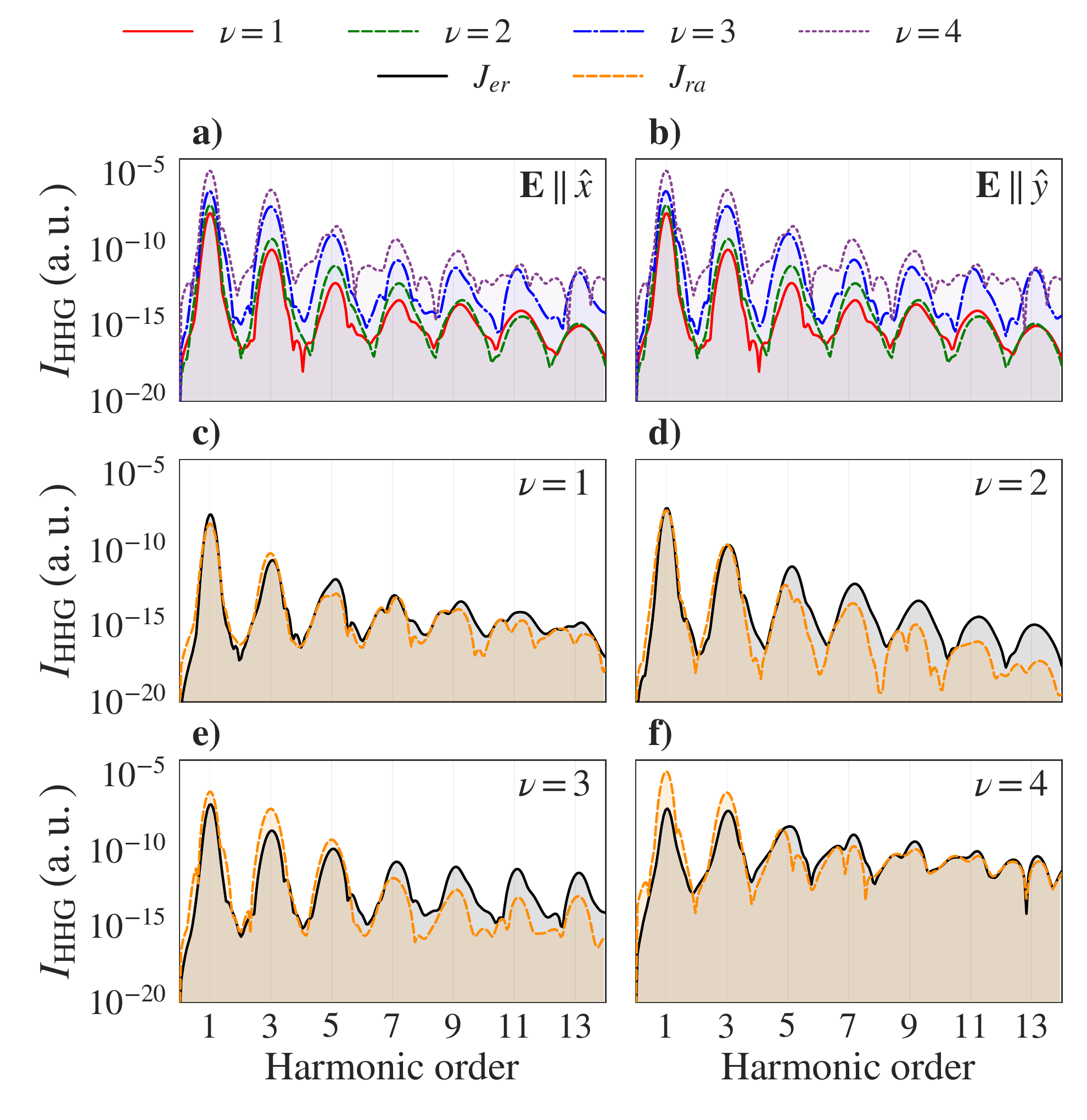}
    \caption{\small{{\bf High-harmonic generation from Weyl and multi-Weyl semimetals.}~Panels (a) and (b) show the total high-harmonic spectra for linearly polarized (LP) driving fields along the $\hat x$ and $\hat y$ directions, respectively, with the four topological charges superimposed.~Panels (c)--(f) display the corresponding decomposition of the laser-driven current into interband ($J_{\rm er}$, black) and intraband ($J_{\rm ra}$, orange) contributions for {$\nu=1,2,3,4$}, respectively, while an $E_x$-polarized driving field interacts with the mWSMs.~The tight-binding parameters of the four models are listed in
    {\SMTabModels} and the laser parameters in
    {\SMTabLaser}. The driving field is $E_0=1.0\times10^{-3}$~a.u.\ ($I_0=3.51\times10^{10}$~W/cm$^2$) with an optical frequency $\omega_0=9.1\times10^{-3}$ a.u. ($\lambda = 5.0~\mu$m).}}
    \label{fig:fig03}
\end{figure}

{
The strong-field HHG calculations use a phenomenological interband
dephasing time of $T_2=110$~a.u.\ ($2.66$~fs). This shorter coherence
time damps the electron--hole polarization and preferentially suppresses
contributions from longer coherent excursions
\cite{VampaPRL2014,VampaPRB2015,GaardeOPG2022}. Representative
calculations at $T_2=1000$~a.u.\ are compared with the main-text HHG
results in Supplementary Figs.~S4--S6.
}

{\color{violet}Although HHG can probe topology in quantum materials, it remains to be established how the monopole charge of Weyl and multi-Weyl nodes is encoded in nonlinear emission~\cite{LvNatureComuni2021,Gopal3PRB2023}. Unlike the weak-field QAT conductivity, HHG is not expected to provide a one-to-one measurement of $\nu$, because the emission depends simultaneously on the interband dipoles, QGT, band dispersion, dynamical phases, and crystalline symmetry; we therefore examine the HHG yield, helicity, CD, and ellipticity dependence as indirect fingerprints, taking the $\nu=1$ WSM as the reference.}

{We begin with linearly polarized (LP) driving fields along the
$\hat{x}$ and $\hat{y}$ directions, whose spectra establish the baseline for
the subsequent polarization-resolved analysis. Figure~\ref{fig:fig03} shows
the corresponding HHG spectra.} ~The overall {emission} strength tends to increase for higher topological charges, with the largest emission obtained for $\nu=4$.~The interband contribution dominates most of the high-order response, {although the intraband current can dominate at the lowest orders, as shown in panels (e) and (f),} providing the microscopic connection between HHG and the quantum geometry discussed in Sec.~\ref{sec:microscopic_currents}.
\begin{figure}[h!]
    \centering
    \includegraphics[width=1.03\textwidth]{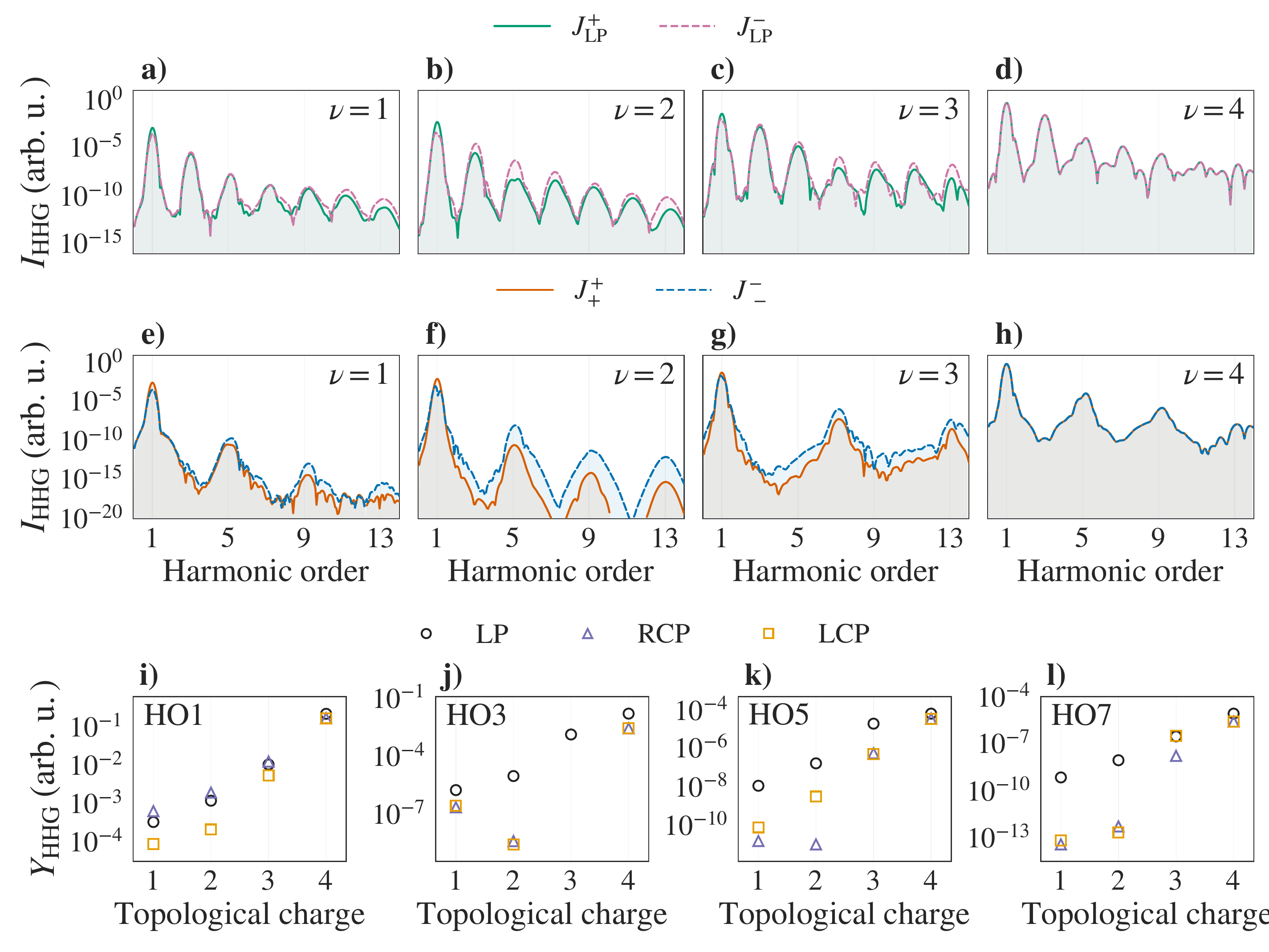}\caption{\small{\bf High-harmonic generation from Weyl and multi-Weyl semimetals.}
Panels
  (a)--(d) show the helicity-resolved harmonic emission generated by a linearly
  polarized (LP) driving field for topological charges {$\nu=1,2,3,4$},
  respectively, decomposed into the right-handed and left-handed circularly polarized (RCP and LCP)
  components, $J_{\rm LP}^{+}$ ({green solid line}) and
  $J_{\rm LP}^{-}$ ({pink dashed line}).~Panels (e)--(h) show the
  corresponding helicity-preserving harmonic channels, $J_{+}^{+}$
  {(orange solid line)} and $J_{-}^{-}$
  {(violet dashed line)}, generated by RCP and LCP driving fields,
  respectively.~Panels (i)--(l) display the harmonic yields of {the first, third, fifth, and seventh harmonic orders (HO1, HO3, HO5, and HO7), respectively,} as a function of the topological charge $\nu$, comparing LP
  {(black circles)}, RCP {(purple triangles)}, and LCP
  (gold squares) excitation; the markers are not
  joined by lines because $\nu$ takes only integer values, and the $\nu=3$ point
  of HO3 is omitted for circular driving, where that channel is
  symmetry-forbidden.~{The same intensity scale is used in panels
  (a)--(h) to facilitate a direct comparison among the different topological
  charges and polarization channels, whereas in (i)--(l) the vertical scale is
  adjusted to the range spanned by each harmonic order.}}
    \label{fig:fig03B}
\end{figure}
\subsection{{Linear and circular driving-field polarizations}}

The dominant character of the interband current allows us to study how $\nu$ enters the nonlinear optical response microscopically.
Hence, the momentum-resolved interband current can be written as
\begin{equation}
j_{\rm er}^{j}({\bf K},t)
\propto
\varepsilon_g({\bf K})
d_{cv}^{*,j}({\bf K},t)
d_{cv}^{i}({\bf K},t')
E_i(t')
e^{-iS({\bf K},t,t')}.
\label{eq:MicrosOptResponse00}
\end{equation}
For the continuum mWSM model of Dantas et al. (see \SMDantas), the
dipole product contains an explicit charge dependence,
\begin{equation}
d_{cv}^{*,j}({\bf k})d_{cv}^{i}({\bf k})
\propto
\nu^2 W_{ji}^{(\nu)}({\bf k}),
\label{eq:dipole_nu_scaling}
\end{equation}
which introduces a local $\nu^2$ contribution to the interband-current
amplitude~\cite{Dantas2018}. Since
$I_{\rm HHG}\propto|J(\omega)|^2$, this matrix-element contribution can
produce an approximate local $\nu^4$ tendency in the intensity. It should
not, however, be interpreted as a universal $I_{\rm HHG}\propto\nu^4$ scaling law: $W_{ji}^{(\nu)}$, the dispersion, resonant phase space, dynamical phases, and crystalline selection rules also change with $\nu$.
This distinction is evident in Fig.~\ref{fig:fig03B}. Under LP driving,
panels (a)--(d) resolve the emitted harmonics into the two circular
components, i.e. the right-handed ($J_{\rm LP}^{+}$) and left-handed ($J_{\rm LP}^{-}$) circularly polarized (RCP and LCP), whereas panels
(e)--(h) compare the helicity-preserving channels $J_{+}^{+}$ and
$J_{-}^{-}$ generated by RCP and LCP driving fields.~Panels~(i)--(l)~summarize the yields of representative harmonic orders (HOs) as a~function of the topological charge.~A remarkable systematic trend~emerges under LP driving: the harmonic yield increases with $\nu$ across~the representative orders considered here, becoming particularly pronounced~for the higher harmonics.~Among the nonlinear observables investigated, this~LP-driven intensity enhancement provides the clearest discrimination across the full sequence of topological charges.~This behavior is consistent with~the charge dependence of the interband dipole products discussed above and~suggests that the HHG intensity retains substantial information about $\nu$.~In contrast, the RCP- and LCP-driven yields exhibit a more complex,~harmonic-dependent evolution, reflecting the additional influence of~circular-transition asymmetries, crystalline symmetry, and selection rules.~These results identify the LP-driven HHG yield as a particularly promising~observable for establishing a quantitative nonlinear connection to the
topological charge.
The circular channels provide a more direct microscopic connection to the
BC.~Defining the circular interband dipoles as
\begin{equation}
d_{cv}^{\pm}
=
\frac{d_{cv}^{x}\pm i d_{cv}^{y}}{\sqrt{2}},
\label{eq:circular_dipoles}
\end{equation}
their local transition strengths satisfy, up to the sign convention for
the circular basis,
\begin{equation}
|d_{cv}^{+}({\bf k})|^2-|d_{cv}^{-}({\bf k})|^2
{=}
\Omega_v^z({\bf k}),
\qquad
|d_{cv}^{+}({\bf k})|^2+|d_{cv}^{-}({\bf k})|^2
{=}
g_{xx}({\bf k})+g_{yy}({\bf k}).
\label{eq:circular_QGT}
\end{equation}
Hence, the microscopic imbalance between opposite circular transitions is~controlled by the BC $\Omega_v^z$, whereas their total strength contains the quantum~metric $g_{ji}$.{\color{violet}~This decomposition is well known~\cite{HolderPRR2020,AhnNatPhys2021} and underlies circular-dichroism probes of topology: in the perturbative regime, the frequency-integrated difference between the depletion rates for opposite helicities is proportional to the Chern number of a filled band~\cite{TranSciAdv2017}. It splits the interband coupling into a chiral part, the difference between the two circular channels, which changes sign with the helicity, and a non-chiral part, their sum. The helicity and CD introduced below compare the two channels and are therefore controlled by the BC. The BC $\Omega_v^z$ is odd under TRS and can cancel upon BZ integration. The trace $g_{xx}+g_{yy}=|d_{cv}^{x}|^2+|d_{cv}^{y}|^2$ is non-negative and even, so it cannot cancel. Integrated over a slice at fixed $k_z$, it is bounded from below by $2\pi|\nu_v(k_z)|$, with $\nu_v(k_z)$ the slice Chern number of Eq.~\eqref{eq:ChernNumberSlices00} (see \SMChern). This is consistent with the $\nu=4$ model discussed below: its CD is strongly suppressed, while its harmonic yield under linear driving remains large.}~The macroscopic circular response is obtained only after these~momentum-resolved contributions, together with their dynamical weights and~phases, are integrated over the full 3D BZ.~Consequently, a strong local~chiral response need not produce a strong macroscopic circular asymmetry, i.e.~symmetry-related regions of the BZ may reinforce or cancel one another.
This microscopic-to-macroscopic connection also clarifies the role of~crystalline symmetry.~For the $C_4$-symmetric models, circular driving~allows harmonics $q=4m\pm1$, whereas the $C_6$-symmetric $\nu=3$ model~obeys $q=6m\pm1$.~The absence of HO3 under circular driving for $\nu=3$~is then a symmetry selection rule rather than a suppression caused~directly by the magnitude of $\nu$.~The HO pattern consequently provides a fingerprint of the crystalline symmetry protecting the multi-Weyl phase, while the polarization asymmetry probes how its chiral quantum geometry survives the BZ integration.
\subsection{Helicity and circular dichroism}
Helicity and CD probe two distinct manifestations of { the} circular
asymmetry.~The normalized helicity ($\tilde h$) of harmonic $m$ generated by an LP
driving field is
\begin{equation}
\widetilde{h}^{(m)}
=
\frac{
I_{\rm LP}^{(m,+)}-I_{\rm LP}^{(m,-)}
}{
I_{\rm LP}^{(m,+)}+I_{\rm LP}^{(m,-)}
},
\label{eqn:helicity}
\end{equation}
where $I_{\rm LP}^{(m,\pm)}$ are the RCP and LCP components of the
emitted harmonic.~Thus, $\widetilde{h}^{(m)}$ measures the circular
polarization imbalance of the emission produced by an LP field.~CD instead compares the harmonic response generated by opposite circular
driving fields,
\begin{equation}
\widetilde{\mathrm{CD}}^{(m)}
=
\frac{
I_{\rm RCP}^{(m)}-I_{\rm LCP}^{(m)}
}{
I_{\rm RCP}^{(m)}+I_{\rm LCP}^{(m)}
},
\label{eqn:circular_dichroism}
\end{equation}
where $I_{\rm RCP}^{(m)}$ and $I_{\rm LCP}^{(m)}$ are obtained from
the corresponding helicity channels $J_{+}^{+}$ and
$J_{-}^{-}$.~Thus, $h$ characterizes the handedness of the emitted
radiation under LP driving, whereas CD measures the sensitivity of the
material to the rotation sense of the driving field.{\color{violet}~Circular dichroism has previously been proposed to probe the Chern number of semimetals, including multi-Weyl semimetals, through the absorption rates of a single continuum node in the perturbative regime~\cite{MandalIJMPB2024}; here we study it in the high-harmonic emission, in lattice models in which nodes of both chiralities contribute.}
\begin{figure}[h!]
    \centering
    \includegraphics[width=0.9\textwidth]{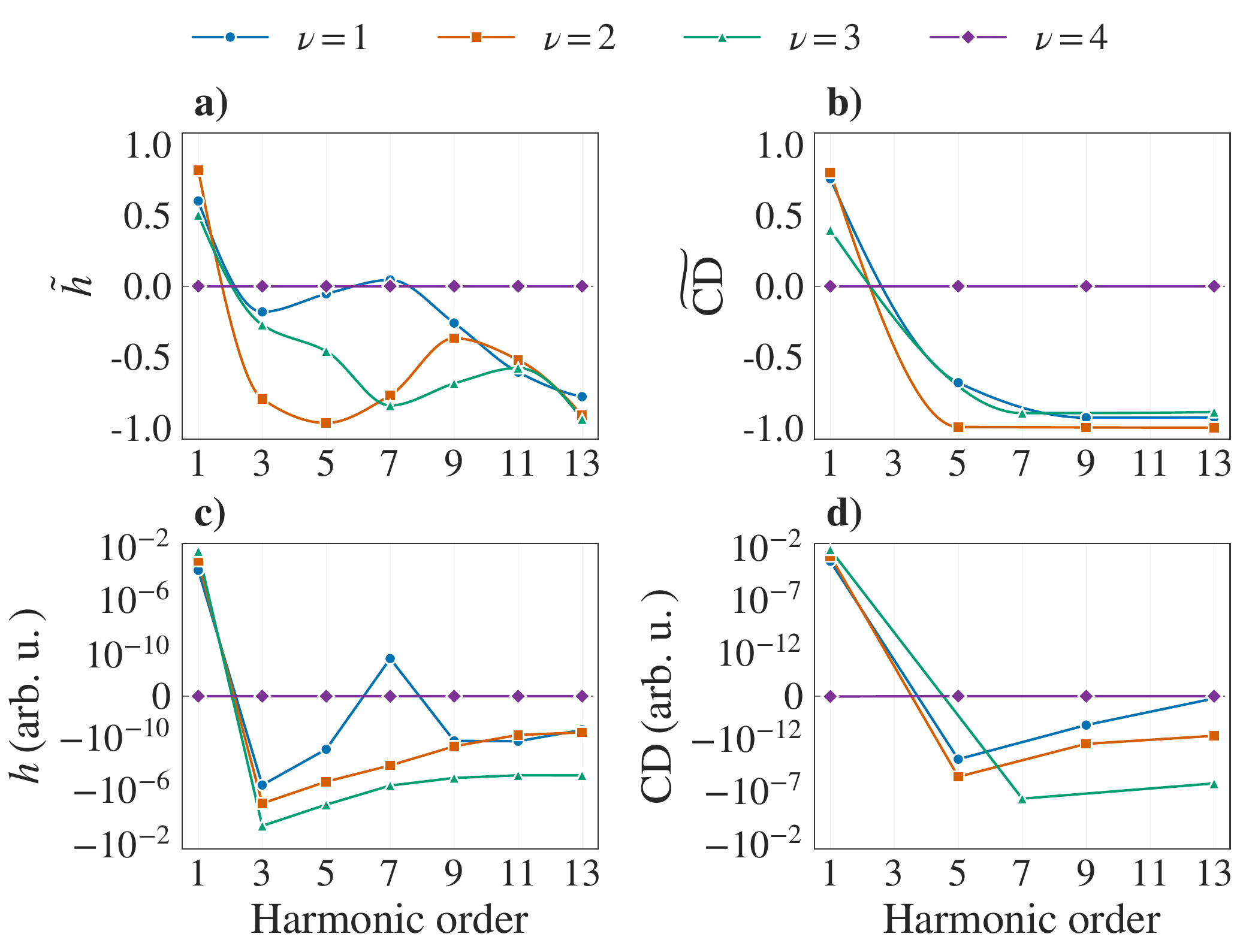}~\caption{\small{\bf Harmonic-resolved helicity and circular dichroism of multi-Weyl~semimetals.}~(a)~Normalized helicity $\tilde h$ and (c) its unnormalized counterpart~for emission generated by an LP field.~(b)~Normalized circular
    dichroism $\widetilde{\rm CD}$ and~(d)~its unnormalized counterpart obtained from~RCP and LCP driving.~The CD is evaluated for the co-rotating~harmonics allowed by the rotational symmetry of each model.~For $\nu=4$, the circular asymmetry is strongly suppressed by
    symmetry.
    }
    \label{fig:fig06}
\end{figure}
Figure~\ref{fig:fig06} shows that $h$ and CD exhibit
{a harmonic-order- and charge-dependent behavior.}~For the first three models and considering Eq.~\eqref{eq:circular_QGT}, the asymmetric circular-dipole texture
allows a finite chiral contribution to survive the 3D BZ integration,
leading to pronounced helicity and dichroic responses at selected harmonic orders.~{These observables are governed by the BC and the QGT: microscopically, the imbalance between opposite circular transitions is the BC itself, Eq.~\eqref{eq:circular_QGT}, so the local circular dichroism does carry the topological structure of the node. What the BZ integration does not preserve is a one-to-one numerical correspondence with $\nu$, which is why these are indirect, though genuinely topological, fingerprints.}

The $\nu=4$ model provides the clearest demonstration of this distinction.
Its individual WNs possess finite local BC and nonzero topological charge,
but TRS imposes
$\boldsymbol{\Omega}(-{\bf k})=-\boldsymbol{\Omega}({\bf k})$. {This demonstrates that material symmetries, particularly TRS, are a crucial consideration when selecting materials in which topological signatures are to be probed through CD.} Consequently, opposite regions of the BZ carry opposite microscopic circular asymmetries, which cancel in the macroscopic response. The nearly balanced RCP and LCP channels and the corresponding suppression of CD therefore do not imply trivial topology; rather, they show that the local topological information is hidden by symmetry after full-BZ integration in { the} case of $\nu=4$.  {\color{violet}To separate the role of the band topology from that of broken TRS, we repeated the circular-driving simulations for $\nu=1$ and $2$ with only $M_0$ changed, so that the same TRS-breaking Hamiltonian becomes either a trivial insulator, with $\nu_v(k_z)=0$ in every slice, or a three-dimensional Chern insulator, with $\nu_v(k_z)=-\nu$ in every slice (\SMTabPhases). The CD of the fundamental is positive and of similar magnitude in the three phases, and therefore reflects the broken TRS. In contrast, the CD of the fifth harmonic, the first co-rotating order above the fundamental, is positive in the trivial phase and negative, between $-0.68$ and $-1.00$, whenever the $k_z$ slices carry a nonzero Chern number, for both charges. The sign of this harmonic CD thus tracks the slice Chern number, which changes by $\nu$ at each Weyl node, rather than the breaking of TRS alone. Under linear driving, the relative phase of the perpendicular and parallel components of the third harmonic shows the same sign change between the trivial and topological phases (\SMFigPerpPar).}

\subsection{Ellipticity dependence}
\begin{figure}[h!]
    \centering
    \includegraphics[width=0.85\textwidth]{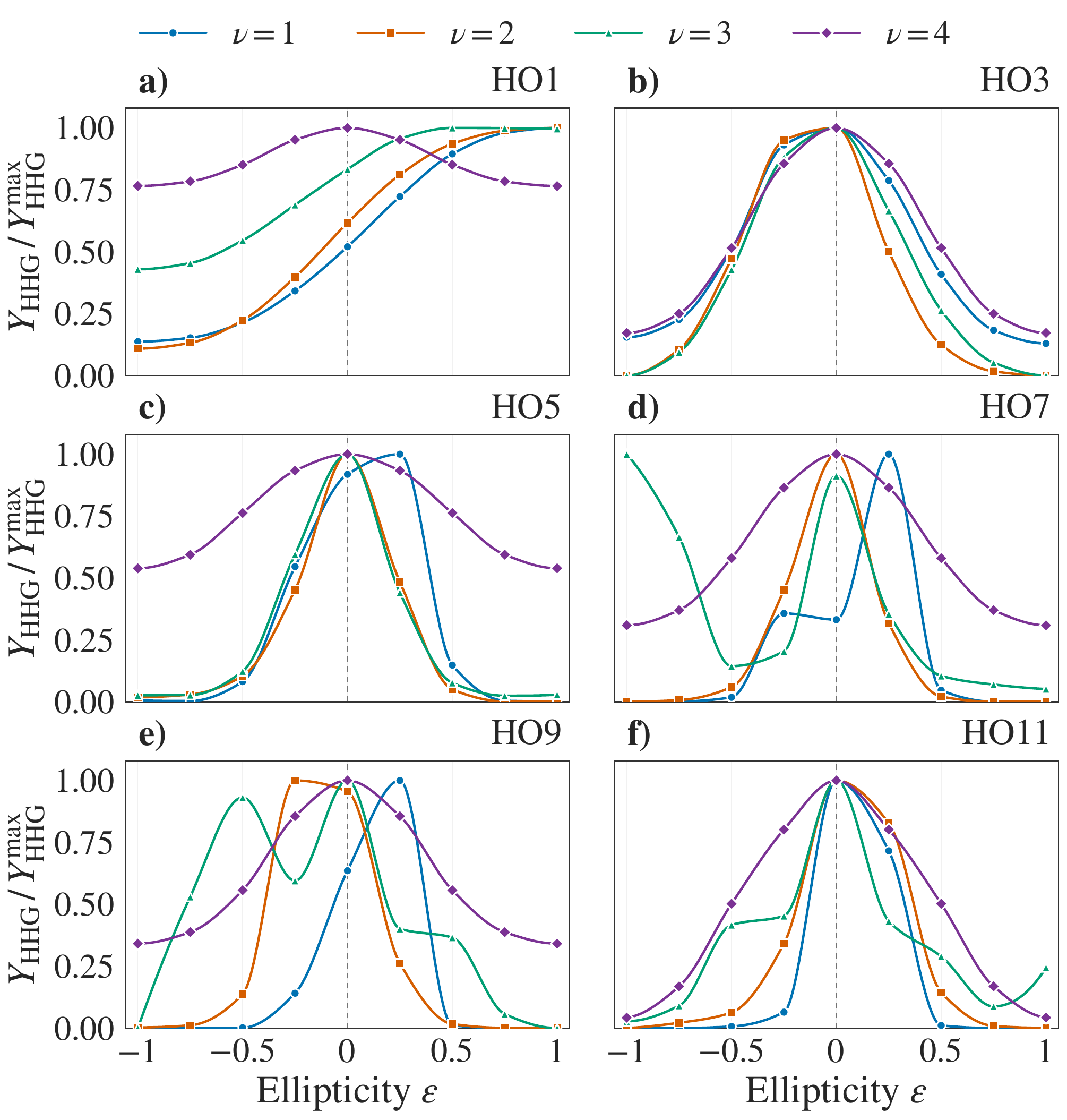}
    \caption{\small{\bf Ellipticity-dependent high harmonic generation yield in multi-Weyl semimetals.} Normalized yields of HO1, HO3, HO5, HO7, HO9, and HO11 as a function of the driving-field ellipticity $\epsilon$ for {$\nu=1,2,3,4$}. Here, $\epsilon=0$ corresponds to LP driving, whereas $\epsilon=\pm1$ correspond to the two circular limits. Suppressed harmonic orders at circular polarization reflect the rotational selection rules of the corresponding Hamiltonians.}
    \label{fig:Fig08}
\end{figure}

The ellipticity dependence provides a continuous connection between LP and circular driving and hence constitutes a complementary probe of the same microscopic circular asymmetry.~Figure~\ref{fig:Fig08} shows the normalized harmonic yield as a function of the driving-field ellipticity~$\epsilon$.~The $\nu=1$ and $2$ models exhibit broadly similar~profiles, with higher harmonics generally favoring nearly linear driving.~In contrast, the $\nu=3$ model develops a pronounced asymmetry under
$\epsilon\rightarrow-\epsilon$, particularly at higher harmonic orders,
revealing a strong sensitivity to the handedness of the driving field.
The $\nu=4$ response is comparatively insensitive to this handedness, consistent with the symmetry cancellation of its macroscopic chiral response (similar in { the} case of the linear optical response in QAT conductivity).

Taken together, the HHG yield, $h$, CD, ellipticity dependence, and symmetry-imposed harmonic selection rules establish an {\it indirect} second optical route for probing the topology of WSMs and mWSMs. {\color{violet}Unlike the weak-field QAT conductivity, they do not provide a one-to-one correspondence with $\nu$, but their systematic dependence on $\nu$, driving polarization, and ellipticity indicates that information about the topological charge is encoded in the HHS response, originating from the topological and quantum-geometric structure of the interband dipoles and shaped by the band dispersion, strong-field dynamics, crystalline symmetry, and BZ integration.}
\section{Conclusion}

{\color{violet}In summary, we have investigated how the topological charge of Weyl and multi-Weyl semimetals is encoded in their optical response, from the weak-field regime at the fundamental frequency to high-harmonic generation.

In the weak-field regime, the anomalous Hall optical conductivity is governed by the BZ-integrated Berry curvature and, for fixed node separation, its static limit scales with $\nu$~\cite{HuangPRB2017,AhnPRB2017}. Our time-domain simulations, based on a complementary derivation from the interband current, reproduce this scaling for $\nu=1,2,3$, confirming that the topological charge can be retrieved optically when symmetry permits a finite transverse current {\color{violet}and the node separation $\Delta k_W$ is known independently}. For the $\nu=4$ model, time-reversal and crystalline symmetries cancel the macroscopic Hall response, even though the same lattice model supports a quantized circular photogalvanic effect of $\pm4$~\cite{CuiPRB2021}.

Under linearly polarized strong-field driving, the harmonic yield increases with $\nu$, consistent with the local $\nu^2$ factor of the interband dipole products in the continuum multi-Weyl model. Helicity, circular dichroism, ellipticity dependence, and dynamical selection rules provide complementary information; for $\nu=4$, circular dichroism is suppressed by time-reversal symmetry while the linearly polarized yield remains large, so that different observables probe complementary manifestations of the topology.

Specifically, we find that (i) within the same time-domain framework used for high-harmonic generation, the weak-field Hall response follows $\nu\,\Delta k_W$ to within a few percent under the dephasing, temperature, chemical-potential, frequency, and node-separation variations quantified here; (ii) the circular dichroism of the co-rotating fifth harmonic changes sign between a trivial phase and phases with nonzero slice Chern numbers of the same TRS-breaking Hamiltonian, whereas that of the emitted radiation at the fundamental frequency does not; and (iii) the cubic symmetry that protects a two-band charge-four node~\cite{CuiPRB2021} forbids any anomalous Hall response~\cite{Nye1957}, so this charge must be measured with probes that resolve individual nodes, such as the quantized circular photogalvanic effect~\cite{CuiPRB2021}.}

\section{Methods}
\label{methods}
\begingroup\color{violet}
We use four two-band tight-binding models with topological-charge
magnitudes $\nu=1$, $2$, $3$, and $4$; their parameters are listed in
\SMTabModels\ and their band structures are shown in \SMFigBands.
{
The $\nu=1$ case corresponds to a conventional WSM, whereas the remaining
models realize multi-Weyl nodes stabilized by crystalline rotational
symmetries.
}

\noindent
(i)~The {tight-binding} model $\mathcal{H}_{1}$
{preserves inversion symmetry (IS) but breaks time-reversal
symmetry (TRS)}:
i)~$\sigma_z\mathcal{H}_1(-{\mathbf{k}})\sigma_z
=\mathcal{H}_1({\mathbf{k}})$ and
ii)~$\sigma_y\mathcal{H}_1^*(-{\mathbf{k}})\sigma_y
\ne\mathcal{H}_1({\mathbf{k}})$.
Thus, the simplest tight-binding Hamiltonian for a
{conventional WSM} reads
{as follows}~\cite{GAO20183205}:
\begin{equation}
    \begin{split}
    \mathcal{H}_{1}(\mathbf{k})=
    & t_x \sin{(a_xk_x)} \sigma_x
    + t_y \sin{(a_yk_y)} \sigma_y \\
    & + (M_0 - t_x \cos{(a_x k_x)} - t_y \cos(a_yk_y)
    -t_z \cos(a_z k_z) )\sigma_z .
    \end{split}
    \label{eqn:Ham_n1}
\end{equation}
\noindent
The parameters $t_x$, $t_y$, and $t_z$ are the electron
{hopping amplitudes along} the $x$, $y$, and $z$ axes,
respectively. $M_0$ is the {band-inversion} parameter, and
$(a_x,a_y,a_z)$ are the lattice constants. This model exhibits
topological charges $\nu=\pm1$ around a pair of WNs located along the
$k_z$ axis, resulting in a linear transverse crossing at the WNs, as shown
in \SMFigBands~\cite{PhysRevB.95.075133}.

\noindent
(ii)~For a mWSM with topological charge {$\nu=2$}, the system
hosts a pair of WNs located along the $k_z$ axis. These nodes are characterized by a quadratic dispersion in the transverse $k_x$--$k_y$ plane, as shown in \SMFigBands. This higher-order crossing is stabilized by the {\color{violet}$C_{4z}$} rotational symmetry{\color{violet}~\cite{Fang2012}}, with TRS broken~\cite{GAO20183205}, leading to the
Hamiltonian
\begin{equation}
    \begin{split}
    \mathcal{H}_{2}(\mathbf{k})=
    & ( t_y \cos(a_yk_y) - t_x \cos{(a_xk_x)} )\sigma_x
    +t_{xy} \sin(a_xk_x) \sin{(a_yk_y)} \sigma_y\\
    &+ (M_0 - t_x \cos{(a_x k_x)} - t_y \cos(a_yk_y)
    -t_z \cos(a_z k_z) )\sigma_z .
    \end{split}
    \label{eqn:Ham_n2}
\end{equation}
Here, $t_x$, $t_y$, and $t_z$ are the hopping parameters along the $x$, $y$,
and $z$ axes, respectively, while $t_{xy}$ is the next-nearest-neighbour
hopping. $M_0$ {controls the band inversion}. For $t_x=t_y$,
the pair of nodes lies on the $k_z$ axis at
$\cos(a_zk_W)=(M_0-t_x-t_y)/t_z$; the choice $M_0=t_x+t_y$ places them at $\pm\pi/(2a_z)$~\cite{GAO20183205}. {\color{violet}The model is also inversion symmetric, $\mathcal{H}_2(-\mathbf{k})=\mathcal{H}_2(\mathbf{k})$.}

\noindent
(iii)~For a topological mWSM with {$\nu=3$}, the system hosts
nodes along the $k_z$ axis whose in-plane winding is cubic,
$(B_x+iB_y)\propto(k_x+ik_y)^3$. The transverse band splitting, however, is
quadratic because a symmetry-allowed $k_\perp^2\sigma_z$ term dominates the
gap, whereas the cubic winding resides in the
$\sigma_x$--$\sigma_y$ sector. In this model, inversion symmetry is
preserved and the higher-order nodes are stabilized by $C_6$ rotational
symmetry, leading to the Hamiltonian{\color{violet}, constructed in this work,}
\begin{equation}
    \begin{split}
        \mathcal{H}_{3}(\mathbf{k})
        &=2t_2 \cos(ak_z)\sigma_z\\
        &+t_0\left[ M-\frac{2}{3}\left(
        \cos(ak_x)
        +2\cos\!\left(\frac{ak_x}{2}\right)
        \cos\!\left(\frac{\sqrt{3}ak_y}{2}\right)
        \right)
        \right.\\
        &\left.
        -\frac{2}{9}\left(
        \cos(\sqrt{3}ak_y)
        +2\cos\!\left(\frac{3ak_x}{2}\right)
        \cos\!\left(\frac{\sqrt{3}ak_y}{2}\right)
        \right)
        \right]\sigma_z \\
        &+2t_1 \left( \sin(2ak_x)
        - \sin(ak_x+a\sqrt3k_y)
        - \sin(ak_x-a\sqrt3k_y) \right)\sigma_x\\
        &+ \frac{2t_1}{3\sqrt3} \left(
        - \sin(2a\sqrt3k_y)
        + \sin(3ak_x+a\sqrt3k_y)
        - \sin(3ak_x-a\sqrt3k_y) \right)\sigma_y .
    \end{split}
    \label{eqn:Ham_n3}
\end{equation}

\noindent
Here $t_1$ sets the in-plane hopping amplitudes that generate the cubic
winding $(B_x+iB_y)\propto(k_x+ik_y)^3$, $t_0$ is the energy scale of the
in-plane mass term, and $t_2$ is the interlayer hopping along $z$.
{
The dimensionless band-inversion parameter $M$ determines the node positions
through $\cos(ak_W)=-\frac{t_0}{2t_2}(M-\frac{8}{3})$; hence,
$M=8/3$ places the nodes at $\pm\pi/(2a)$. This model describes a stacked
honeycomb lattice with a triangular Bravais lattice and a rhombic-prism BZ.
}

\noindent
(iv)~For {$\nu=4$}, we investigate a mWSM model that hosts WNs
at the high-symmetry points $\Gamma=(0,0,0)$ and
$R=\frac{\pi}{a}(1,1,1)$, each carrying a monopole-charge magnitude of four.
The Hamiltonian reads~\cite{CuiPRB2021}
\begin{equation}
    \begin{split}
        \mathcal{H}_{4}(\mathbf{k})=
        &t_1\left(\cos(ak_x)+\cos(ak_y)+\cos(ak_z)\right)\sigma_0\\
        &+t_2\sin(ak_x)\sin(ak_y)\sin(ak_z)\,\sigma_y\\
        &+3t_3\left(\cos(ak_x)-\cos(ak_y)\right)\sigma_x\\
        &-\sqrt3t_3\left(\cos(ak_x)+\cos(ak_y)
        -2\cos(ak_z)\right)\sigma_z .
    \end{split}
    \label{eqn:Ham_n4}
\end{equation}
It preserves the rotation symmetries $\mathcal{C}_{3,111}$,
$\mathcal{C}_{2x}$, $\mathcal{C}_{2z}$, and $\mathcal{C}_{2,110}$, as well
as TRS $\mathcal{T}$, with $t_1$, $t_2$, and $t_3$ the hopping parameters.

{
As in the $\nu=3$ lattice model, the near-node dispersion of the $\nu=4$ model does not directly equal its monopole charge.
}
The band splitting around the charge-four node is quadratic along
generic directions and cubic along the four $\langle111\rangle$ axes,
along which the $\sigma_x$ and $\sigma_z$ components of
Eq.~\eqref{eqn:Ham_n4} vanish identically. In particular, the transverse cut displayed in
\SMFigBands{} for $\nu=4$ is taken along $[11\bar{2}]$ and corresponds to
$\varepsilon_g(k_\perp)=\sqrt{3}\,t_3a^2k_\perp^2$. The monopole charge
therefore does not originate from a quartic band dispersion but from the
winding of $\hat{\mathbf{d}}(\mathbf{k})$.

The term proportional to $\sigma_0$ shifts both bands equally at each momentum and places the
two nodes at different energies,
{$\Delta\varepsilon_{\Gamma R}=6t_1$}.
It leaves the band gap $\varepsilon_g=2|\mathbf{d}(\mathbf{k})|$, the
transition dipoles, and the Berry curvature unchanged. Its contribution to
the current cancels upon integration over the Brillouin zone because the
band populations satisfy $\rho_{cc}+\rho_{vv}=1$; the optical response is therefore insensitive to $t_1$.
\endgroup

\backmatter
\bmhead{Supplementary information}
Supplementary Information accompanies this paper.

\bmhead{Acknowledgements}
J.G., V.B., D.V., and A.C. acknowledge the Sistema Nacional de Investigaci\'on de Panam\'a for partial financial support. We thank~Prof.~M.~Santamar\'ia and Prof.~N.~Correa for logistical support at the Centro de Investigaci\'on con T\'ecnicas Nucleares, Universidad de Panam\'a.~A.C. thanks the Sherlock Cluster at Stanford University for generous computational time.~This work was supported by the Institute for Basic Science (IBS), Korea under Project Code IBS-R014-A1. D.K. acknowledges support from the National Research Foundation of Korea grants (Grant no. NRF-2023R1A2C2007998). This study was also supported by the MSIT (Ministry of Science and ICT), Korea, under the ITRC (Information Technology Research Center) support program (Grant no. IITP-2023-RS-2022-00164799) supervised by the IITP (Institute for Information Communications Technology Planning Evaluation).

\section*{Declarations}
\bmhead{Data availability}

\bmhead{Competing interests}
The authors declare no competing interests.
\bmhead{Author contributions} A.C., V.Y., and A.S. conceived the research questions.~J.G., V.B., and D.V. contributed equally to this work through manuscript and figure preparation and numerical simulations. A.C., J.G., and D.V. wrote the manuscript. D.K. and A.C. developed the numerical methodology. A.C., J.G., D.V., C.G. and V.Y. discussed and developed the weak-field analytical derivation. W.G., C.G., D.K., and D.R. contributed to the scientific discussion of the core research questions. A.C., V.S., D.K. and A.S. developed the full multi-Weyl semimetal models. All authors reviewed the manuscript and contributed to improving its presentation.

\newpage
\clearpage
\bibliography{apssamp}

\begin{thebibliography}{10}
\expandafter\ifx\csname url\endcsname\relax
  \def\url#1{\burl{#1}}\fi
\expandafter\ifx\csname urlprefix\endcsname\relax\def\urlprefix{URL }\fi
\providecommand{\bibinfo}[2]{#2}
\providecommand{\eprint}[2][]{\url{#2}}
\providecommand{\doi}[1]{\url{https://doi.org/#1}}
\bibcommenthead

\bibitem{BurkovPRL2016}
\bibinfo{author}{Burkov, A.~A.} \& \bibinfo{author}{Kim, Y.~B.}
\newblock \bibinfo{title}{${\mathbb{z}}_{2}$ and chiral anomalies in topological dirac semimetals}.
\newblock \emph{\bibinfo{journal}{Phys. Rev. Lett.}} \textbf{\bibinfo{volume}{117}}, \bibinfo{pages}{136602} (\bibinfo{year}{2016}).
\newblock \urlprefix\url{https://link.aps.org/doi/10.1103/PhysRevLett.117.136602}.

\bibitem{ZeePUP2010}
\bibinfo{author}{Zee, A.}
\newblock \emph{\bibinfo{title}{Quantum Field Theory in a Nutshell: Second Edition}} In a Nutshell (\bibinfo{publisher}{Princeton University Press}, \bibinfo{year}{2010}).
\newblock \urlprefix\url{https://books.google.com.pa/books?id=n8Mmbjtco78C}.

\bibitem{RevModPhys.87.137}
\bibinfo{author}{Elliott, S.~R.} \& \bibinfo{author}{Franz, M.}
\newblock \bibinfo{title}{Colloquium: Majorana fermions in nuclear, particle, and solid-state physics}.
\newblock \emph{\bibinfo{journal}{Rev. Mod. Phys.}} \textbf{\bibinfo{volume}{87}}, \bibinfo{pages}{137--163} (\bibinfo{year}{2015}).
\newblock \urlprefix\url{https://link.aps.org/doi/10.1103/RevModPhys.87.137}.

\bibitem{WanPRB2011}
\bibinfo{author}{Wan, X.}, \bibinfo{author}{Turner, A.~M.}, \bibinfo{author}{Vishwanath, A.} \& \bibinfo{author}{Savrasov, S.~Y.}
\newblock \bibinfo{title}{Topological semimetal and fermi-arc surface states in the electronic structure of pyrochlore iridates}.
\newblock \emph{\bibinfo{journal}{Phys. Rev. B}} \textbf{\bibinfo{volume}{83}}, \bibinfo{pages}{205101} (\bibinfo{year}{2011}).
\newblock \urlprefix\url{https://link.aps.org/doi/10.1103/PhysRevB.83.205101}.

\bibitem{BurkovPRL2011}
\bibinfo{author}{Burkov, A.~A.} \& \bibinfo{author}{Balents, L.}
\newblock \bibinfo{title}{Weyl semimetal in a topological insulator multilayer}.
\newblock \emph{\bibinfo{journal}{Phys. Rev. Lett.}} \textbf{\bibinfo{volume}{107}}, \bibinfo{pages}{127205} (\bibinfo{year}{2011}).
\newblock \urlprefix\url{https://link.aps.org/doi/10.1103/PhysRevLett.107.127205}.

\bibitem{BurkovNatMat2016}
\bibinfo{author}{Burkov, A.~A.}
\newblock \bibinfo{title}{Topological semimetals}.
\newblock \emph{\bibinfo{journal}{Nature Materials}} \textbf{\bibinfo{volume}{15}}, \bibinfo{pages}{1145--1148} (\bibinfo{year}{2016}).
\newblock \urlprefix\url{https://doi.org/10.1038/nmat4788}.

\bibitem{Armitage2018}
\bibinfo{author}{Armitage, N.~P.}, \bibinfo{author}{Mele, E.~J.} \& \bibinfo{author}{Vishwanath, A.}
\newblock \bibinfo{title}{Weyl and dirac semimetals in three-dimensional solids}.
\newblock \emph{\bibinfo{journal}{Rev. Mod. Phys.}} \textbf{\bibinfo{volume}{90}}, \bibinfo{pages}{015001} (\bibinfo{year}{2018}).

\bibitem{XuSci2015}
\bibinfo{author}{Xu, S.-Y.} \emph{et~al.}
\newblock \bibinfo{title}{Discovery of a weyl fermion semimetal and topological fermi arcs}.
\newblock \emph{\bibinfo{journal}{Science}} \textbf{\bibinfo{volume}{349}}, \bibinfo{pages}{613--617} (\bibinfo{year}{2015}).
\newblock \urlprefix\url{https://www.science.org/doi/abs/10.1126/science.aaa9297}.

\bibitem{XuNatPhys2015}
\bibinfo{author}{Xu, S.-Y.} \emph{et~al.}
\newblock \bibinfo{title}{Discovery of a weyl fermion state with fermi arcs in niobium arsenide}.
\newblock \emph{\bibinfo{journal}{Nature Physics}} \textbf{\bibinfo{volume}{11}}, \bibinfo{pages}{748--754} (\bibinfo{year}{2015}).
\newblock \urlprefix\url{https://doi.org/10.1038/nphys3437}.

\bibitem{Xu2Sci2015}
\bibinfo{author}{Xu, S.-Y.} \emph{et~al.}
\newblock \bibinfo{title}{Experimental discovery of a topological weyl semimetal state in tap}.
\newblock \emph{\bibinfo{journal}{Science Advances}} \textbf{\bibinfo{volume}{1}}, \bibinfo{pages}{e1501092} (\bibinfo{year}{2015}).
\newblock \urlprefix\url{https://www.science.org/doi/abs/10.1126/sciadv.1501092}.

\bibitem{Nielsen1NPB1981}
\bibinfo{author}{Nielsen, H.~B.} \& \bibinfo{author}{Ninomiya, M.}
\newblock \bibinfo{title}{{Absence of Neutrinos on a Lattice. 1. Proof by Homotopy Theory}}.
\newblock \emph{\bibinfo{journal}{Nucl. Phys. B}} \textbf{\bibinfo{volume}{185}}, \bibinfo{pages}{20} (\bibinfo{year}{1981}).
\newblock \bibinfo{note}{[Erratum: Nucl.Phys.B 195, 541 (1982)]}.

\bibitem{Nielsen2NPB1981}
\bibinfo{author}{Nielsen, H.~B.} \& \bibinfo{author}{Ninomiya, M.}
\newblock \bibinfo{title}{{Absence of Neutrinos on a Lattice. 2. Intuitive Topological Proof}}.
\newblock \emph{\bibinfo{journal}{Nucl. Phys. B}} \textbf{\bibinfo{volume}{193}}, \bibinfo{pages}{173--194} (\bibinfo{year}{1981}).

\bibitem{BurkovPRL2014}
\bibinfo{author}{Burkov, A.~A.}
\newblock \bibinfo{title}{Anomalous hall effect in weyl metals}.
\newblock \emph{\bibinfo{journal}{Phys. Rev. Lett.}} \textbf{\bibinfo{volume}{113}}, \bibinfo{pages}{187202} (\bibinfo{year}{2014}).
\newblock \urlprefix\url{https://link.aps.org/doi/10.1103/PhysRevLett.113.187202}.

\bibitem{Nielsen1983}
\bibinfo{author}{Nielsen, H.~B.} \& \bibinfo{author}{Ninomiya, M.}
\newblock \bibinfo{title}{The adler-bell-jackiw anomaly and weyl fermions in a crystal}.
\newblock \emph{\bibinfo{journal}{Phys. Lett. B}} \textbf{\bibinfo{volume}{130}}, \bibinfo{pages}{389--396} (\bibinfo{year}{1983}).

\bibitem{HuangPRX2015}
\bibinfo{author}{Huang, X.} \emph{et~al.}
\newblock \bibinfo{title}{Observation of the chiral-anomaly-induced negative magnetoresistance in 3d weyl semimetal taas}.
\newblock \emph{\bibinfo{journal}{Phys. Rev. X}} \textbf{\bibinfo{volume}{5}}, \bibinfo{pages}{031023} (\bibinfo{year}{2015}).
\newblock \urlprefix\url{https://link.aps.org/doi/10.1103/PhysRevX.5.031023}.

\bibitem{MorimotoSciAdv2016}
\bibinfo{author}{Morimoto, T.} \& \bibinfo{author}{Nagaosa, N.}
\newblock \bibinfo{title}{Topological nature of nonlinear optical effects in solids}.
\newblock \emph{\bibinfo{journal}{Science Advances}} \textbf{\bibinfo{volume}{2}}, \bibinfo{pages}{e1501524} (\bibinfo{year}{2016}).
\newblock \urlprefix\url{https://www.science.org/doi/abs/10.1126/sciadv.1501524}.

\bibitem{HubenerNatComm2017}
\bibinfo{author}{H\"ubener, H.}, \bibinfo{author}{Sentef, M.}, \bibinfo{author}{De~Giovannini, U.} \& \bibinfo{author}{et~al.}
\newblock \bibinfo{title}{Creating stable {Floquet--Weyl} semimetals by laser-driving of {3D Dirac} materials}.
\newblock \emph{\bibinfo{journal}{Nature Communications}} \textbf{\bibinfo{volume}{8}}, \bibinfo{pages}{13940} (\bibinfo{year}{2017}).
\newblock \urlprefix\url{https://doi.org/10.1038/ncomms13940}.

\bibitem{XuPRL2011}
\bibinfo{author}{Xu, G.}, \bibinfo{author}{Weng, H.}, \bibinfo{author}{Wang, Z.}, \bibinfo{author}{Dai, X.} \& \bibinfo{author}{Fang, Z.}
\newblock \bibinfo{title}{Chern semimetal and the quantized anomalous hall effect in ${\mathrm{hgcr}}_{2}{\mathrm{se}}_{4}$}.
\newblock \emph{\bibinfo{journal}{Phys. Rev. Lett.}} \textbf{\bibinfo{volume}{107}}, \bibinfo{pages}{186806} (\bibinfo{year}{2011}).
\newblock \urlprefix\url{https://link.aps.org/doi/10.1103/PhysRevLett.107.186806}.

\bibitem{Fang2012}
\bibinfo{author}{Fang, C.}, \bibinfo{author}{Gilbert, M.~J.}, \bibinfo{author}{Dai, X.} \& \bibinfo{author}{Bernevig, B.~A.}
\newblock \bibinfo{title}{Multi-weyl topological semimetals stabilized by point group symmetry}.
\newblock \emph{\bibinfo{journal}{Phys. Rev. Lett.}} \textbf{\bibinfo{volume}{108}}, \bibinfo{pages}{266802} (\bibinfo{year}{2012}).

\bibitem{HuangPNAS2016}
\bibinfo{author}{Huang, S.-M.} \emph{et~al.}
\newblock \bibinfo{title}{New type of weyl semimetal with quadratic double weyl fermions}.
\newblock \emph{\bibinfo{journal}{Proceedings of the National Academy of Sciences}} \textbf{\bibinfo{volume}{113}}, \bibinfo{pages}{1180–1185} (\bibinfo{year}{2016}).
\newblock \urlprefix\url{http://dx.doi.org/10.1073/pnas.1514581113}.

\bibitem{Liu2017}
\bibinfo{author}{Liu, Q.} \& \bibinfo{author}{Zunger, A.}
\newblock \bibinfo{title}{Predicted realization of cubic dirac fermion in quasi-one-dimensional transition-metal monochalcogenides}.
\newblock \emph{\bibinfo{journal}{Phys. Rev. X}} \textbf{\bibinfo{volume}{7}}, \bibinfo{pages}{021019} (\bibinfo{year}{2017}).

\bibitem{Zhang2020}
\bibinfo{author}{Zhang, T.}, \bibinfo{author}{Takahashi, R.}, \bibinfo{author}{Fang, C.} \& \bibinfo{author}{Murakami, S.}
\newblock \bibinfo{title}{Twofold quadruple weyl nodes in chiral cubic crystals}.
\newblock \emph{\bibinfo{journal}{Phys. Rev. B}} \textbf{\bibinfo{volume}{102}}, \bibinfo{pages}{125148} (\bibinfo{year}{2020}).

\bibitem{CuiPRB2021}
\bibinfo{author}{Cui, C.}, \bibinfo{author}{Li, X.-P.}, \bibinfo{author}{Ma, D.-S.}, \bibinfo{author}{Yu, Z.-M.} \& \bibinfo{author}{Yao, Y.}
\newblock \bibinfo{title}{Charge-four weyl point: Minimum lattice model and chirality-dependent properties}.
\newblock \emph{\bibinfo{journal}{Phys. Rev. B}} \textbf{\bibinfo{volume}{104}}, \bibinfo{pages}{075115} (\bibinfo{year}{2021}).

\bibitem{HuangPRB2017}
\bibinfo{author}{Huang, Z.-M.}, \bibinfo{author}{Zhou, J.} \& \bibinfo{author}{Shen, S.-Q.}
\newblock \bibinfo{title}{Topological responses from chiral anomaly in multi-weyl semimetals}.
\newblock \emph{\bibinfo{journal}{Phys. Rev. B}} \textbf{\bibinfo{volume}{96}}, \bibinfo{pages}{085201} (\bibinfo{year}{2017}).
\newblock \urlprefix\url{https://link.aps.org/doi/10.1103/PhysRevB.96.085201}.

\bibitem{AhnPRB2017}
\bibinfo{author}{Ahn, S.}, \bibinfo{author}{Mele, E.~J.} \& \bibinfo{author}{Min, H.}
\newblock \bibinfo{title}{Optical conductivity of multi-weyl semimetals}.
\newblock \emph{\bibinfo{journal}{Phys. Rev. B}} \textbf{\bibinfo{volume}{95}}, \bibinfo{pages}{161112} (\bibinfo{year}{2017}).
\newblock \urlprefix\url{https://link.aps.org/doi/10.1103/PhysRevB.95.161112}.

\bibitem{Gopal3PRB2023}
\bibinfo{author}{Bharti, A.} \& \bibinfo{author}{Dixit, G.}
\newblock \bibinfo{title}{Role of topological charges in the nonlinear optical response from weyl semimetals}.
\newblock \emph{\bibinfo{journal}{Phys. Rev. B}} \textbf{\bibinfo{volume}{107}}, \bibinfo{pages}{224308} (\bibinfo{year}{2023}).
\newblock \urlprefix\url{https://link.aps.org/doi/10.1103/PhysRevB.107.224308}.

\bibitem{Kargarian2015}
\bibinfo{author}{Kargarian, M.}, \bibinfo{author}{Randeria, M.} \& \bibinfo{author}{Trivedi, N.}
\newblock \bibinfo{title}{Theory of {K}err and {F}araday rotations and linear dichroism in topological {W}eyl semimetals}.
\newblock \emph{\bibinfo{journal}{Scientific Reports}} \textbf{\bibinfo{volume}{5}}, \bibinfo{pages}{12683} (\bibinfo{year}{2015}).

\bibitem{Ghosh2023}
\bibinfo{author}{Ghosh, S.}, \bibinfo{author}{Sahoo, A.} \& \bibinfo{author}{Nandy, S.}
\newblock \bibinfo{title}{Theoretical investigations on {K}err and {F}araday rotations in topological multi-{W}eyl semimetals}.
\newblock \emph{\bibinfo{journal}{SciPost Physics}} \textbf{\bibinfo{volume}{15}}, \bibinfo{pages}{133} (\bibinfo{year}{2023}).

\bibitem{BreunigNatRevPhys2022}
\bibinfo{author}{Breunig, O.} \& \bibinfo{author}{Ando, Y.}
\newblock \bibinfo{title}{Opportunities in topological insulator devices}.
\newblock \emph{\bibinfo{journal}{Nat. Rev. Phys.}} \textbf{\bibinfo{volume}{4}}, \bibinfo{pages}{184--193} (\bibinfo{year}{2022}).

\bibitem{WangiScience2021}
\bibinfo{author}{Wang, F.~K.}, \bibinfo{author}{Yang, S.~J.} \& \bibinfo{author}{Zhai, T.~Y.}
\newblock \bibinfo{title}{{2D} {Bi$_2$Se$_3$} materials for optoelectronics}.
\newblock \emph{\bibinfo{journal}{iScience}} \textbf{\bibinfo{volume}{24}}, \bibinfo{pages}{103291} (\bibinfo{year}{2021}).

\bibitem{ProvostCMP1980}
\bibinfo{author}{Provost, J.~P.} \& \bibinfo{author}{Vallee, G.}
\newblock \bibinfo{title}{Riemannian structure on manifolds of quantum states}.
\newblock \emph{\bibinfo{journal}{Communications in Mathematical Physics}} \textbf{\bibinfo{volume}{76}}, \bibinfo{pages}{289–301} (\bibinfo{year}{1980}).
\newblock \urlprefix\url{http://dx.doi.org/10.1007/bf02193559}.

\bibitem{RestaTEPJB2011}
\bibinfo{author}{Resta, R.}
\newblock \bibinfo{title}{The insulating state of matter: a geometrical theory}.
\newblock \emph{\bibinfo{journal}{The European Physical Journal B}} \textbf{\bibinfo{volume}{79}}, \bibinfo{pages}{121–137} (\bibinfo{year}{2011}).
\newblock \urlprefix\url{http://dx.doi.org/10.1140/epjb/e2010-10874-4}.

\bibitem{AhnPRX2020}
\bibinfo{author}{Ahn, J.}, \bibinfo{author}{Guo, G.-Y.} \& \bibinfo{author}{Nagaosa, N.}
\newblock \bibinfo{title}{Low-frequency divergence and quantum geometry of the bulk photovoltaic effect in topological semimetals}.
\newblock \emph{\bibinfo{journal}{Physical Review X}} \textbf{\bibinfo{volume}{10}} (\bibinfo{year}{2020}).
\newblock \urlprefix\url{http://dx.doi.org/10.1103/physrevx.10.041041}.

\bibitem{VampaPRL2014}
\bibinfo{author}{Vampa, G.}, \bibinfo{author}{McDonald, C.~R.}, \bibinfo{author}{Orlando, G.} \emph{et~al.}
\newblock \bibinfo{title}{Theoretical analysis of high-harmonic generation in solids}.
\newblock \emph{\bibinfo{journal}{Phys. Rev. Lett.}} \textbf{\bibinfo{volume}{113}}, \bibinfo{pages}{073901} (\bibinfo{year}{2014}).
\newblock \urlprefix\url{https://link.aps.org/doi/10.1103/PhysRevLett.113.073901}.

\bibitem{OsikaPRX2017}
\bibinfo{author}{Osika, E.~N.}, \bibinfo{author}{Chac\'on, A.}, \bibinfo{author}{Ortmann, L.} \emph{et~al.}
\newblock \bibinfo{title}{Wannier-bloch approach to localization in high-harmonics generation in solids}.
\newblock \emph{\bibinfo{journal}{Phys. Rev. X}} \textbf{\bibinfo{volume}{7}}, \bibinfo{pages}{021017} (\bibinfo{year}{2017}).
\newblock \urlprefix\url{https://link.aps.org/doi/10.1103/PhysRevX.7.021017}.

\bibitem{LvNatureComuni2021}
\bibinfo{author}{Lv, Y.~Y.}, \bibinfo{author}{Xu, J.}, \bibinfo{author}{Han, S.} \emph{et~al.}
\newblock \bibinfo{title}{High-harmonic generation in weyl semimetal $\beta$-wp\textsubscript{2} crystals}.
\newblock \emph{\bibinfo{journal}{Nat. Commun.}} \textbf{\bibinfo{volume}{12}}, \bibinfo{pages}{6437} (\bibinfo{year}{2021}).
\newblock \urlprefix\url{https://doi.org/10.1038/s41467-021-26766-y}.

\bibitem{UzanNaturePhotonics2020}
\bibinfo{author}{Uzan, A.~J.}, \bibinfo{author}{Orenstein, G.}, \bibinfo{author}{Jiménez-Gal\'an, A.} \emph{et~al.}
\newblock \bibinfo{title}{Attosecond spectral singularities in solid-state high-harmonic generation}.
\newblock \emph{\bibinfo{journal}{Nat. Photon.}} \textbf{\bibinfo{volume}{14}}, \bibinfo{pages}{183--187} (\bibinfo{year}{2020}).
\newblock \urlprefix\url{https://doi.org/10.1038/s41566-019-0574-4}.

\bibitem{LangerNature2016}
\bibinfo{author}{Langer, F.}, \bibinfo{author}{Hohenleutner, M.}, \bibinfo{author}{Schmid, C.} \emph{et~al.}
\newblock \bibinfo{title}{Lightwave-driven quasiparticle collisions on a subcycle timescale}.
\newblock \emph{\bibinfo{journal}{Nature}} \textbf{\bibinfo{volume}{533}}, \bibinfo{pages}{225--229} (\bibinfo{year}{2016}).
\newblock \urlprefix\url{https://doi.org/10.1038/nature17958}.

\bibitem{ReimannNature2018}
\bibinfo{author}{Reimann, J.}, \bibinfo{author}{Schlauderer, S.}, \bibinfo{author}{Schmid, C.~P.} \emph{et~al.}
\newblock \bibinfo{title}{Subcycle observation of lightwave-driven dirac currents in a topological surface band}.
\newblock \emph{\bibinfo{journal}{Nature}} \textbf{\bibinfo{volume}{562}}, \bibinfo{pages}{396--400} (\bibinfo{year}{2018}).
\newblock \urlprefix\url{https://doi.org/10.1038/s41586-018-0544-x}.

\bibitem{KimIOPP2024}
\bibinfo{author}{Kim, J.}, \bibinfo{author}{Kang, H.}, \bibinfo{author}{Elu, U.} \emph{et~al.}
\newblock \bibinfo{title}{Tunable uv $\sim$ ir frequency comb generation via high-order sideband generation}.
\newblock \emph{\bibinfo{journal}{Jpn. J. Appl. Phys}} \textbf{\bibinfo{volume}{63}}, \bibinfo{pages}{082003} (\bibinfo{year}{2024}).
\newblock \urlprefix\url{https://dx.doi.org/10.35848/1347-4065/ad68f1}.

\bibitem{LaninOptica2017}
\bibinfo{author}{Lanin, A.~A.}, \bibinfo{author}{Stepanov, E.~A.} \emph{et~al.}
\newblock \bibinfo{title}{Mapping the electron band structure by intraband high-harmonic generation in solids}.
\newblock \emph{\bibinfo{journal}{Optica}} \textbf{\bibinfo{volume}{4}}, \bibinfo{pages}{516--519} (\bibinfo{year}{2017}).
\newblock \urlprefix\url{https://opg.optica.org/optica/abstract.cfm?URI=optica-4-5-516}.

\bibitem{LuuNatureComuni2018}
\bibinfo{author}{Luu, T.} \& \bibinfo{author}{Wörner, H.}
\newblock \bibinfo{title}{Measurement of the berry curvature of solids using high-harmonic spectroscopy}.
\newblock \emph{\bibinfo{journal}{Nat. Commun.}} \textbf{\bibinfo{volume}{9}}, \bibinfo{pages}{916} (\bibinfo{year}{2018}).
\newblock \urlprefix\url{https://doi.org/10.1038/s41467-018-03397-4}.

\bibitem{VampaPRL2015}
\bibinfo{author}{Vampa, G.}, \bibinfo{author}{Hammond, T.~J.}, \bibinfo{author}{Thir\'e, N.} \emph{et~al.}
\newblock \bibinfo{title}{All-optical reconstruction of crystal band structure}.
\newblock \emph{\bibinfo{journal}{Phys. Rev. Lett.}} \textbf{\bibinfo{volume}{115}}, \bibinfo{pages}{193603} (\bibinfo{year}{2015}).
\newblock \urlprefix\url{https://link.aps.org/doi/10.1103/PhysRevLett.115.193603}.

\bibitem{YouNaturePhysics2017}
\bibinfo{author}{You, Y.}, \bibinfo{author}{Reis, D.} \& \bibinfo{author}{Ghimire, S.}
\newblock \bibinfo{title}{Anisotropic high-harmonic generation in bulk crystals}.
\newblock \emph{\bibinfo{journal}{Nature Phys.}} \textbf{\bibinfo{volume}{13}}, \bibinfo{pages}{345--349} (\bibinfo{year}{2017}).
\newblock \urlprefix\url{https://doi.org/10.1038/nphys3955}.

\bibitem{HHGSolidsMoS2}
\bibinfo{author}{Liu, H.} \emph{et~al.}
\newblock \bibinfo{title}{High-harmonic generation from an atomically thin semiconductor}.
\newblock \emph{\bibinfo{journal}{Nature Phys.}} \textbf{\bibinfo{volume}{13}}, \bibinfo{pages}{262--265} (\bibinfo{year}{2017}).

\bibitem{LangerNature2018}
\bibinfo{author}{Langer, F.}, \bibinfo{author}{Schmid, C.~P.}, \bibinfo{author}{Schlauderer, S.} \emph{et~al.}
\newblock \bibinfo{title}{Lightwave valleytronics in a monolayer of tungsten diselenide}.
\newblock \emph{\bibinfo{journal}{Nature}} \textbf{\bibinfo{volume}{557}}, \bibinfo{pages}{76--80} (\bibinfo{year}{2018}).
\newblock \urlprefix\url{https://doi.org/10.1038/s41586-018-0013-6}.

\bibitem{HeinrichNatureComuni2021}
\bibinfo{author}{Heinrich, T.}, \bibinfo{author}{Taucer, M.}, \bibinfo{author}{Kfir, O.} \emph{et~al.}
\newblock \bibinfo{title}{Chiral high-harmonic generation and spectroscopy on solid surfaces using polarization-tailored strong fields}.
\newblock \emph{\bibinfo{journal}{Nat. Commun.}} \textbf{\bibinfo{volume}{12}}, \bibinfo{pages}{3723} (\bibinfo{year}{2021}).
\newblock \urlprefix\url{https://doi.org/10.1038/s41467-021-23999-9}.

\bibitem{MitraNature2024}
\bibinfo{author}{Mitra, S.}, \bibinfo{author}{Jimenez-Galan, A.}, \bibinfo{author}{Aulich, M.} \emph{et~al.}
\newblock \bibinfo{title}{Light-wave-controlled haldane model in monolayer hexagonal boron nitride}.
\newblock \emph{\bibinfo{journal}{Nature}} \textbf{\bibinfo{volume}{628}}, \bibinfo{pages}{752--757} (\bibinfo{year}{2024}).

\bibitem{Gopal1PRB2023}
\bibinfo{author}{Bharti, A.}, \bibinfo{author}{Ivanov, M.} \& \bibinfo{author}{Dixit, G.}
\newblock \bibinfo{title}{How massless are weyl fermions in weyl semimetals}.
\newblock \emph{\bibinfo{journal}{Phys. Rev. B}} \textbf{\bibinfo{volume}{108}}, \bibinfo{pages}{L020305} (\bibinfo{year}{2023}).
\newblock \urlprefix\url{https://link.aps.org/doi/10.1103/PhysRevB.108.L020305}.

\bibitem{Gopal2PRB2023}
\bibinfo{author}{Bharti, A.} \& \bibinfo{author}{Dixit, G.}
\newblock \bibinfo{title}{Tailoring photocurrent in weyl semimetals via intense laser irradiation}.
\newblock \emph{\bibinfo{journal}{Phys. Rev. B}} \textbf{\bibinfo{volume}{108}}, \bibinfo{pages}{L161113} (\bibinfo{year}{2023}).
\newblock \urlprefix\url{https://link.aps.org/doi/10.1103/PhysRevB.108.L161113}.

\bibitem{BaykushevaNanoLetters2021}
\bibinfo{author}{Baykusheva, D.}, \bibinfo{author}{Chacón, A.}, \bibinfo{author}{Lu, J.} \emph{et~al.}
\newblock \bibinfo{title}{All-optical probe of three-dimensional topological insulators based on high-harmonic generation by circularly polarized laser fields}.
\newblock \emph{\bibinfo{journal}{Nano Lett.}} \textbf{\bibinfo{volume}{21}}, \bibinfo{pages}{8970--8978} (\bibinfo{year}{2021}).
\newblock \urlprefix\url{https://doi.org/10.1021/acs.nanolett.1c02145}.

\bibitem{BaykushevaPRA2021}
\bibinfo{author}{Baykusheva, D.}, \bibinfo{author}{Chac\'on, A.}, \bibinfo{author}{Kim, D.} \emph{et~al.}
\newblock \bibinfo{title}{Strong-field physics in three-dimensional topological insulators}.
\newblock \emph{\bibinfo{journal}{Phys. Rev. A}} \textbf{\bibinfo{volume}{103}}, \bibinfo{pages}{023101} (\bibinfo{year}{2021}).
\newblock \urlprefix\url{https://link.aps.org/doi/10.1103/PhysRevA.103.023101}.

\bibitem{ChaconPRB2020}
\bibinfo{author}{Chac\'on, A.}, \bibinfo{author}{Kim, D.}, \bibinfo{author}{Zhu, W.} \emph{et~al.}
\newblock \bibinfo{title}{Circular dichroism in higher-order harmonic generation: Heralding topological phases and transitions in chern insulators}.
\newblock \emph{\bibinfo{journal}{Phys. Rev. B}} \textbf{\bibinfo{volume}{102}}, \bibinfo{pages}{134115} (\bibinfo{year}{2020}).

\bibitem{HeideNaturePhotonics2022}
\bibinfo{author}{Heide, C.}, \bibinfo{author}{Kobayashi, Y.}, \bibinfo{author}{Baykusheva, D.~R.} \emph{et~al.}
\newblock \bibinfo{title}{Probing topological phase transitions using high-harmonic generation}.
\newblock \emph{\bibinfo{journal}{Nat. Photon.}} \textbf{\bibinfo{volume}{16}}, \bibinfo{pages}{620--624} (\bibinfo{year}{2022}).
\newblock \urlprefix\url{https://doi.org/10.1038/s41566-022-01050-7}.

\bibitem{KimMDPI2022}
\bibinfo{author}{Kim, D.}, \bibinfo{author}{Lee, Y.}, \bibinfo{author}{Chacón, A.} \& \bibinfo{author}{Kim, D.-E.}
\newblock \bibinfo{title}{Effect of interlayer coupling and symmetry on high-order harmonic generation from monolayer and bilayer hexagonal boron nitride}.
\newblock \emph{\bibinfo{journal}{Symmetry}} \textbf{\bibinfo{volume}{14}}, \bibinfo{pages}{84} (\bibinfo{year}{2022}).
\newblock \urlprefix\url{https://doi.org/10.3390/sym14010084}.

\bibitem{AtsushiPRB2024}
\bibinfo{author}{Ono, A.}, \bibinfo{author}{Okumura, S.}, \bibinfo{author}{Imai, S.} \emph{et~al.}
\newblock \bibinfo{title}{High harmonic generation from electrons moving in topological spin textures}.
\newblock \emph{\bibinfo{journal}{Phys. Rev. B}} \textbf{\bibinfo{volume}{110}}, \bibinfo{pages}{125111} (\bibinfo{year}{2024}).
\newblock \urlprefix\url{https://link.aps.org/doi/10.1103/PhysRevB.110.125111}.

\bibitem{SchmidNature2021}
\bibinfo{author}{Schmid, C.~P.}, \bibinfo{author}{Weigl, L.}, \bibinfo{author}{Grössing, P.} \emph{et~al.}
\newblock \bibinfo{title}{Tunable non-integer high-harmonic generation in a topological insulator}.
\newblock \emph{\bibinfo{journal}{Nature}} \textbf{\bibinfo{volume}{593}}, \bibinfo{pages}{385--390} (\bibinfo{year}{2021}).

\bibitem{SilvaNatPho2019}
\bibinfo{author}{Silva, R. E.~F.}, \bibinfo{author}{Jiménez-Gal\'an, A.}, \bibinfo{author}{Amorim, B.} \emph{et~al.}
\newblock \bibinfo{title}{Topological strong-field physics on sub-laser-cycle timescale}.
\newblock \emph{\bibinfo{journal}{Nat. Photon.}} \textbf{\bibinfo{volume}{13}}, \bibinfo{pages}{849--854} (\bibinfo{year}{2019}).

\bibitem{KimJourPhy2023}
\bibinfo{author}{Kim, D.}, \bibinfo{author}{Chacón, A.} \& \bibinfo{author}{Kim, D.~E.}
\newblock \bibinfo{title}{High-order harmonics from elliptically polarized laser for classification of topological states in 2d chern insulators and 2d topological insulators}.
\newblock \emph{\bibinfo{journal}{J. Phys. Condens. Matter}} \textbf{\bibinfo{volume}{35}}, \bibinfo{pages}{495602} (\bibinfo{year}{2023}).

\bibitem{YangPRB2011}
\bibinfo{author}{Yang, K.-Y.}, \bibinfo{author}{Lu, Y.-M.} \& \bibinfo{author}{Ran, Y.}
\newblock \bibinfo{title}{Quantum hall effects in a {Weyl} semimetal: Possible application in pyrochlore iridates}.
\newblock \emph{\bibinfo{journal}{Phys. Rev. B}} \textbf{\bibinfo{volume}{84}}, \bibinfo{pages}{075129} (\bibinfo{year}{2011}).

\bibitem{YuePRA2020}
\bibinfo{author}{Yue, L.} \& \bibinfo{author}{Gaarde, M.~B.}
\newblock \bibinfo{title}{Structure gauges and laser gauges for the semiconductor bloch equations in high-order harmonic generation in solids}.
\newblock \emph{\bibinfo{journal}{Phys. Rev. A}} \textbf{\bibinfo{volume}{101}}, \bibinfo{pages}{053411} (\bibinfo{year}{2020}).
\newblock \urlprefix\url{https://link.aps.org/doi/10.1103/PhysRevA.101.053411}.

\bibitem{GaardeOPG2022}
\bibinfo{author}{Yue, L.} \& \bibinfo{author}{Gaarde, M.~B.}
\newblock \bibinfo{title}{Introduction to theory of high-harmonic generation in solids: tutorial}.
\newblock \emph{\bibinfo{journal}{J. Opt. Soc. Am. B}} \textbf{\bibinfo{volume}{39}}, \bibinfo{pages}{535--555} (\bibinfo{year}{2022}).
\newblock \urlprefix\url{https://opg.optica.org/josab/abstract.cfm?URI=josab-39-2-535}.

\bibitem{MaNatMat2021}
\bibinfo{author}{Ma, Q.}, \bibinfo{author}{Grushin, A.~G.} \& \bibinfo{author}{Burch, K.~S.}
\newblock \bibinfo{title}{Topology and geometry under the nonlinear electromagnetic spotlight}.
\newblock \emph{\bibinfo{journal}{Nature Materials}} \textbf{\bibinfo{volume}{20}}, \bibinfo{pages}{1601–1614} (\bibinfo{year}{2021}).
\newblock \urlprefix\url{http://dx.doi.org/10.1038/s41563-021-00992-7}.

\bibitem{TormaPRL2023}
\bibinfo{author}{Törmä, P.}
\newblock \bibinfo{title}{Essay: Where can quantum geometry lead us?}
\newblock \emph{\bibinfo{journal}{Physical Review Letters}} \textbf{\bibinfo{volume}{131}} (\bibinfo{year}{2023}).
\newblock \urlprefix\url{http://dx.doi.org/10.1103/physrevlett.131.240001}.

\bibitem{AhnNatPhys2021}
\bibinfo{author}{Ahn, J.}, \bibinfo{author}{Guo, G.-Y.}, \bibinfo{author}{Nagaosa, N.} \& \bibinfo{author}{Vishwanath, A.}
\newblock \bibinfo{title}{Riemannian geometry of resonant optical responses}.
\newblock \emph{\bibinfo{journal}{Nature Physics}} \textbf{\bibinfo{volume}{18}}, \bibinfo{pages}{290–295} (\bibinfo{year}{2021}).
\newblock \urlprefix\url{http://dx.doi.org/10.1038/s41567-021-01465-z}.

\bibitem{JiangPRL2018}
\bibinfo{author}{Jiang, S.} \emph{et~al.}
\newblock \bibinfo{title}{Role of the transition dipole amplitude and phase on the generation of odd and even high-order harmonics in crystals}.
\newblock \emph{\bibinfo{journal}{Physical Review Letters}} \textbf{\bibinfo{volume}{120}} (\bibinfo{year}{2018}).
\newblock \urlprefix\url{http://dx.doi.org/10.1103/physrevlett.120.253201}.

\bibitem{HolderPRR2020}
\bibinfo{author}{Holder, T.}, \bibinfo{author}{Kaplan, D.} \& \bibinfo{author}{Yan, B.}
\newblock \bibinfo{title}{Consequences of time-reversal-symmetry breaking in the light-matter interaction: Berry curvature, quantum metric, and diabatic motion}.
\newblock \emph{\bibinfo{journal}{Physical Review Research}} \textbf{\bibinfo{volume}{2}}, \bibinfo{pages}{033100} (\bibinfo{year}{2020}).
\newblock \urlprefix\url{http://dx.doi.org/10.1103/physrevresearch.2.033100}.

\bibitem{BhallaPRL2022}
\bibinfo{author}{Bhalla, P.}, \bibinfo{author}{Das, K.}, \bibinfo{author}{Culcer, D.} \& \bibinfo{author}{Agarwal, A.}
\newblock \bibinfo{title}{Resonant second-harmonic generation as a probe of quantum geometry}.
\newblock \emph{\bibinfo{journal}{Physical Review Letters}} \textbf{\bibinfo{volume}{129}} (\bibinfo{year}{2022}).
\newblock \urlprefix\url{http://dx.doi.org/10.1103/physrevlett.129.227401}.

\bibitem{Dantas2018}
\bibinfo{author}{Dantas, R. M.~A.}, \bibinfo{author}{Pe{\~n}a-Benitez, F.}, \bibinfo{author}{Roy, B.} \& \bibinfo{author}{Sur{\'o}wka, P.}
\newblock \bibinfo{title}{Magnetotransport in multi-weyl semimetals: a kinetic theory approach}.
\newblock \emph{\bibinfo{journal}{Journal of High Energy Physics}} \textbf{\bibinfo{volume}{2018}}, \bibinfo{pages}{69} (\bibinfo{year}{2018}).

\bibitem{AshcroftMermin1976}
\bibinfo{author}{Ashcroft, N.~W.} \& \bibinfo{author}{Mermin, N.~D.}
\newblock \emph{\bibinfo{title}{Solid State Physics}}  (\bibinfo{publisher}{Holt, Rinehart and Winston}, \bibinfo{address}{New York}, \bibinfo{year}{1976}).

\bibitem{VampaPRB2015}
\bibinfo{author}{Vampa, G.}, \bibinfo{author}{McDonald, C.~R.}, \bibinfo{author}{Orlando, G.}, \bibinfo{author}{Corkum, P.~B.} \& \bibinfo{author}{Brabec, T.}
\newblock \bibinfo{title}{Semiclassical analysis of high harmonic generation in bulk crystals}.
\newblock \emph{\bibinfo{journal}{Physical Review B}} \textbf{\bibinfo{volume}{91}}, \bibinfo{pages}{064302} (\bibinfo{year}{2015}).
\newblock \urlprefix\url{http://dx.doi.org/10.1103/physrevb.91.064302}.

\bibitem{AlonPRL1998}
\bibinfo{author}{Alon, O.~E.}, \bibinfo{author}{Averbukh, V.} \& \bibinfo{author}{Moiseyev, N.}
\newblock \bibinfo{title}{Selection rules for the high harmonic generation spectra}.
\newblock \emph{\bibinfo{journal}{Phys. Rev. Lett.}} \textbf{\bibinfo{volume}{80}}, \bibinfo{pages}{3743--3746} (\bibinfo{year}{1998}).

\bibitem{NeufeldNatCommun2019}
\bibinfo{author}{Neufeld, O.}, \bibinfo{author}{Podolsky, D.} \& \bibinfo{author}{Cohen, O.}
\newblock \bibinfo{title}{Floquet group theory and its application to selection rules in harmonic generation}.
\newblock \emph{\bibinfo{journal}{Nat. Commun.}} \textbf{\bibinfo{volume}{10}}, \bibinfo{pages}{405} (\bibinfo{year}{2019}).

\bibitem{MulserBauer2010}
\bibinfo{author}{Mulser, P.} \& \bibinfo{author}{Bauer, D.}
\newblock \emph{\bibinfo{title}{High Power Laser--Matter Interaction}} Vol. \bibinfo{volume}{238} of \emph{\bibinfo{series}{Springer Tracts in Modern Physics}} (\bibinfo{publisher}{Springer}, \bibinfo{address}{Berlin, Heidelberg}, \bibinfo{year}{2010}).

\bibitem{JosueTELORSep2026}
\bibinfo{author}{Gonz{\'a}lez, J.} \emph{et~al.}
\newblock \bibinfo{title}{Topology encoded in the linear optical response} (\bibinfo{year}{2026}).
\newblock \bibinfo{note}{Manuscript submitted}.

\bibitem{CulcerPRB2017}
\bibinfo{author}{Culcer, D.}, \bibinfo{author}{Sekine, A.} \& \bibinfo{author}{MacDonald, A.~H.}
\newblock \bibinfo{title}{Interband coherence response to electric fields in crystals: {Berry}-phase contributions and disorder effects}.
\newblock \emph{\bibinfo{journal}{Phys. Rev. B}} \textbf{\bibinfo{volume}{96}}, \bibinfo{pages}{035106} (\bibinfo{year}{2017}).

\bibitem{MedicPRB2024}
\bibinfo{author}{Medic, L.}, \bibinfo{author}{Mravlje, J.}, \bibinfo{author}{Ram{\v{s}}ak, A.} \& \bibinfo{author}{Rejec, T.}
\newblock \bibinfo{title}{High-harmonic generation in semi-{Dirac} and {Weyl} semimetals with broken time-reversal symmetry: Exploration of the merging of {Weyl} nodes}.
\newblock \emph{\bibinfo{journal}{Phys. Rev. B}} \textbf{\bibinfo{volume}{109}}, \bibinfo{pages}{205130} (\bibinfo{year}{2024}).

\bibitem{AshbyPRB2014}
\bibinfo{author}{Ashby, P. E.~C.} \& \bibinfo{author}{Carbotte, J.~P.}
\newblock \bibinfo{title}{Chiral anomaly and optical absorption in {Weyl} semimetals}.
\newblock \emph{\bibinfo{journal}{Phys. Rev. B}} \textbf{\bibinfo{volume}{89}}, \bibinfo{pages}{245121} (\bibinfo{year}{2014}).

\bibitem{Nye1957}
\bibinfo{author}{Nye, J.~F.}
\newblock \emph{\bibinfo{title}{Physical Properties of Crystals: Their Representation by Tensors and Matrices}}  (\bibinfo{publisher}{Clarendon Press}, \bibinfo{address}{Oxford}, \bibinfo{year}{1957}).

\bibitem{XiaoRMP2010}
\bibinfo{author}{Xiao, D.}, \bibinfo{author}{Chang, M.-C.} \& \bibinfo{author}{Niu, Q.}
\newblock \bibinfo{title}{Berry phase effects on electronic properties}.
\newblock \emph{\bibinfo{journal}{Rev. Mod. Phys.}} \textbf{\bibinfo{volume}{82}}, \bibinfo{pages}{1959--2007} (\bibinfo{year}{2010}).
\newblock \urlprefix\url{https://link.aps.org/doi/10.1103/RevModPhys.82.1959}.

\bibitem{NagaosaRMP2010}
\bibinfo{author}{Nagaosa, N.}, \bibinfo{author}{Sinova, J.}, \bibinfo{author}{Onoda, S.}, \bibinfo{author}{MacDonald, A.~H.} \& \bibinfo{author}{Ong, N.~P.}
\newblock \bibinfo{title}{Anomalous {Hall} effect}.
\newblock \emph{\bibinfo{journal}{Rev. Mod. Phys.}} \textbf{\bibinfo{volume}{82}}, \bibinfo{pages}{1539--1592} (\bibinfo{year}{2010}).

\bibitem{TranSciAdv2017}
\bibinfo{author}{Tran, D.~T.}, \bibinfo{author}{Dauphin, A.}, \bibinfo{author}{Grushin, A.~G.}, \bibinfo{author}{Zoller, P.} \& \bibinfo{author}{Goldman, N.}
\newblock \bibinfo{title}{Probing topology by “heating”: Quantized circular dichroism in ultracold atoms}.
\newblock \emph{\bibinfo{journal}{Science Advances}} \textbf{\bibinfo{volume}{3}} (\bibinfo{year}{2017}).
\newblock \urlprefix\url{http://dx.doi.org/10.1126/sciadv.1701207}.

\bibitem{MandalIJMPB2024}
\bibinfo{author}{Mandal, I.}
\newblock \bibinfo{title}{Signatures of two- and three-dimensional semimetals from circular dichroism}.
\newblock \emph{\bibinfo{journal}{Int. J. Mod. Phys. B}} \textbf{\bibinfo{volume}{38}}, \bibinfo{pages}{2450216} (\bibinfo{year}{2024}).

\bibitem{GAO20183205}
\bibinfo{author}{Gao, Z.-P.}, \bibinfo{author}{Li, Z.} \& \bibinfo{author}{Zhang, D.-W.}
\newblock \bibinfo{title}{Three-dimensional quantum hall effect in weyl and double-weyl semimetals}.
\newblock \emph{\bibinfo{journal}{Physics Letters A}} \textbf{\bibinfo{volume}{382}}, \bibinfo{pages}{3205--3210} (\bibinfo{year}{2018}).

\bibitem{PhysRevB.95.075133}
\bibinfo{author}{McCormick, T.~M.}, \bibinfo{author}{Kimchi, I.} \& \bibinfo{author}{Trivedi, N.}
\newblock \bibinfo{title}{Minimal models for topological weyl semimetals}.
\newblock \emph{\bibinfo{journal}{Phys. Rev. B}} \textbf{\bibinfo{volume}{95}}, \bibinfo{pages}{075133} (\bibinfo{year}{2017}).

\end{thebibliography}

\end{document}